\documentclass{article}
\usepackage{iclr2027_conference,times}
\iclrfinalcopy
\usepackage{amsmath,amssymb,amsthm,booktabs,float,graphicx,microtype,multirow}
\usepackage[hidelinks]{hyperref}
\hypersetup{
  pdftitle={Energy-Decrease Training for Learned Conjugate Directions},
  pdfauthor={Reza Akbarian Bafghi, Rahul Sharma, John L. Davenport, Maziar Raissi}
}
\usepackage{url}
\usepackage{placeins}

\title{Energy-Decrease Training for\\
Learned Conjugate Directions}
\author{
\textbf{Reza Akbarian Bafghi}$^{1}$ \quad \textbf{Rahul Sharma}$^{2}$\\
\textbf{John L. Davenport}$^{2}$ \quad \textbf{Maziar Raissi}$^{3}$\\[3pt]
$^{1}$University of Colorado Boulder \quad $^{2}$Vinci4D\\
$^{3}$University of California, Riverside\\[3pt]
\texttt{reza.akbarianbafghi@colorado.edu} \quad \texttt{rahul.sharma@vinci4d.ai}\\
\texttt{johnny@vinci4d.ai} \quad \texttt{maziar.raissi@ucr.edu}
}

\newcommand{\method}{\textsc{E-DCDM}}

\begin{document}
\maketitle

\begin{abstract}
Learned iterative solvers are often trained without solution labels by minimizing
post-correction residuals. For symmetric positive-definite systems, this can
underweight low-eigenvalue error that remains large in the solution. The
energy-decrease variant of the Deep Conjugate Direction Method (\method{})
trains learned conjugate directions to maximize exact one-step energy decrease,
normalized by the error energy visible on a small coarse space. The loss uses
no solution labels and leaves the deployed solver unchanged. With identical
networks and matched recurrent training states, it reduces solution error by
factors of $6.6$--$9.8$ across paired seeds on Darcy and screened Poisson after
eight operator products under a shared optimizer recipe. Separately tuning each
loss reduces the screened-Poisson gain to factors of $3.3$--$5.4$. Tests on fresh
data with fixed checkpoints preserve the advantage. Numerical eigenmode and
weighting controls support contributions from both spectral priorities and
training-state weighting. Extensions to 3D operators and static linear
elasticity show that solution error can improve while residual error grows.
Coarse-space selection remains empirical, and the timing results do not
establish a general advantage over classical solvers or algebraic multigrid.
Code: \url{https://github.com/rezaakb/E-DCDM}.
\end{abstract}

\section{Introduction}

Neural operators amortize families of PDE solves into fast predictions
\citep{Li2020FourierNO,Kovachki2021NeuralOL}. When a prediction must satisfy a
tight tolerance, it can initialize an iterative corrector rather than replace
one. This pattern appears in residual correction
\citep{Cao2022ResidualbasedEC,Jha2023ResidualbasedEC}, neural preconditioning
\citep{Rudikov2024NeuralOM,Li2025NeuralPO}, and learned iterative solvers. The
Deep Conjugate Direction Method (DCDM), for example, learns full-field search
directions without solution labels by minimizing the residual left after an
exact line step \citep{Kaneda2023DCDM}.

That observable objective is not neutral. Let the symmetric positive-definite
matrix $A$ define $Au=b$, let $x$ be an approximate solution, and let
$e=u-x$ be its error. For orthonormal eigenpairs
$A\phi_i=\lambda_i\phi_i$, coefficients $c_i=\phi_i^\top e$, and energy norm
$\|e\|_A^2=e^\top Ae$,
\begin{equation}
 \|e\|_2^2=\sum_i c_i^2,\qquad
 \|e\|_A^2=\sum_i \lambda_i c_i^2,\qquad
 \|Ae\|_2^2=\sum_i \lambda_i^2c_i^2. \label{eq:spectral_blindness}
\end{equation}
Energy gives the intermediate weighting. Low-eigenvalue error can dominate
$L^2$ while contributing little to residual norm, a classical motivation for
multigrid, deflation, and energy minimization. Our question is deliberately
narrower: \emph{if a neural network supplies conjugate search directions, how
much does changing only its training objective matter?} In a controlled study of
the objective, not of solver competitiveness, we find that it matters
substantially.

\begin{figure*}[t]
\centering
\includegraphics[width=0.88\textwidth]{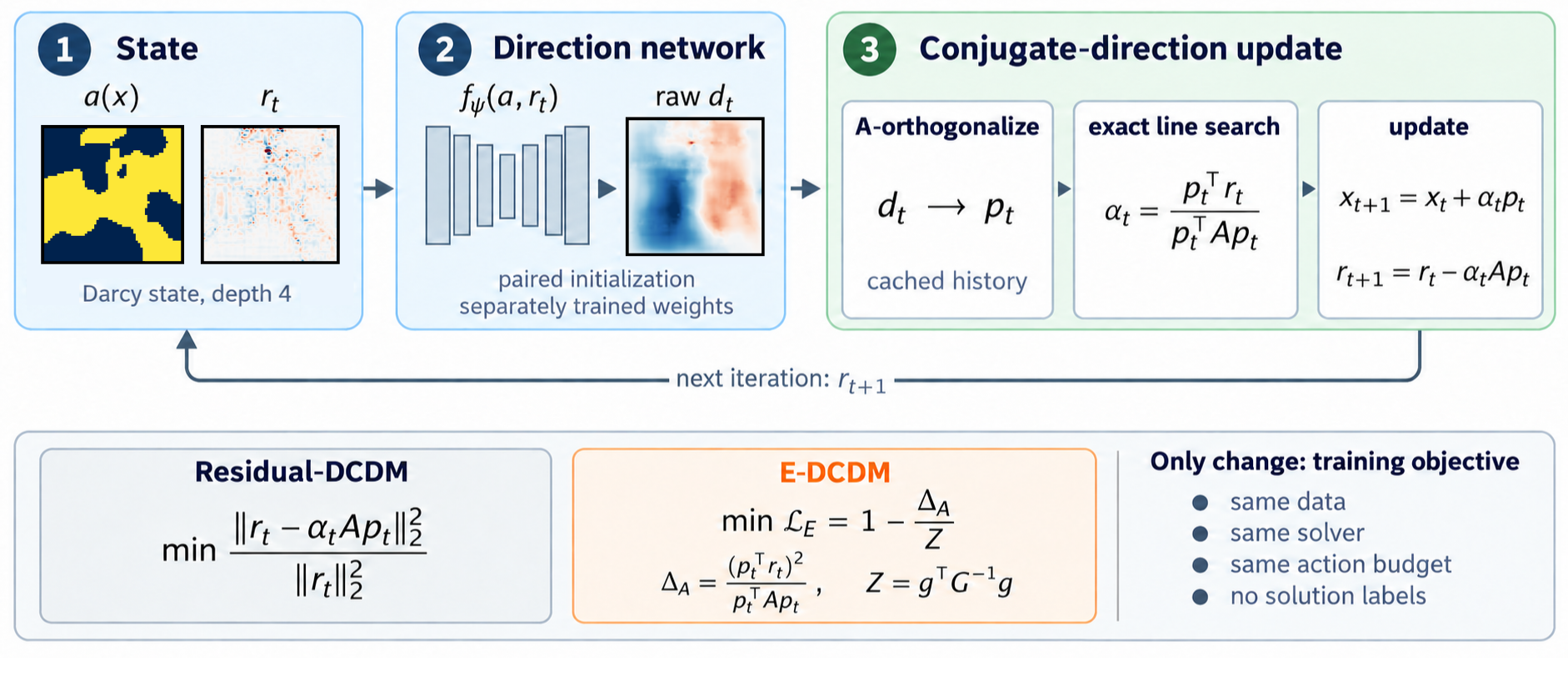}
\vspace{-5mm}
\caption{\method{} changes only the training loss inside a shared learned
conjugate-direction solver. The network maps the current operator and residual
to a raw direction; cached $A$-orthogonalization, exact line search, and the
recurrent update are identical in both arms. The heatmaps show one real Darcy
validation state at recurrent depth four; raw $d_t$ is produced by the selected
\method{} checkpoint, with residual and direction colors independently
zero-centered and scaled.}
\label{fig:method_overview}
\end{figure*}

We call our method Energy-DCDM (\method{}). For residual $r=b-Ax$ and a
candidate deployed direction $p$, it maximizes the exact energy decrease
$(p^\top r)^2/(p^\top Ap)$, normalized by the error energy visible on a coarse
space. The matched Residual-DCDM baseline instead minimizes the normalized
post-line-step residual (Figure~\ref{fig:method_overview}). The primary comparison
shares the network, per-seed initialization, problem instances, optimizer,
cached-span projection, exact line search, and eight-operator-product budget.
Both losses train on the same fixed mixture of warm starts and later solver
states with their cached histories; we call this the \emph{matched
recurrent-state condition}. Each loss selects its checkpoint using its own
validation objective. A separate control tunes the optimizer for each loss.

Across all three paired seeds, \method{} lowers field error on both 2D families;
the advantage persists after separate optimizer tuning on screened Poisson
(Section~\ref{sec:main}). Because the original evaluation sets informed
development, we also test fixed checkpoints on fresh data. These checks preserve
the ranking but do not undo the earlier use of evaluation results.

The complete loss has two ingredients: the energy decrease rewards a direction
within a state, and the coarse normalizer weights states during training.
Eigenmode and weighting controls examine their contributions
(Section~\ref{sec:controls}). Selecting a normalizer on a new problem remains
empirical and, in our selection procedure, uses solved development cases.
The 3D and elasticity studies use different normalizers; they do not establish
transfer of the 2D sine basis. Across these tests, lower field error need not
mean lower residual error or shorter runtime
(Sections~\ref{sec:boundary}--\ref{sec:cost}).

Our contributions are:
\begin{itemize}
  \item \textbf{A training loss.} A solution-free, coarse-normalized exact
  energy-decrease objective for learned conjugate directions, with no change to
  the deployed solver.
  \item \textbf{A controlled evaluation.} Matched recurrent states, paired seeds,
  optimizer and architecture controls in two 2D families, followed by fresh-data
  checks with fixed models.
  \item \textbf{Evidence about the mechanism and scope.} Numerical eigenmode and
  weighting controls, empirical normalizer guidance, and studies of resolution,
  3D operators, elasticity, and computational cost.
\end{itemize}

\section{Setting and residual-blind error}\label{sec:setting}

For a coefficient field $a$, consider
\begin{equation}
 A(a)u=b,\quad A(a)=A(a)^\top\succ0,\quad
 e_t=u-x_t,\quad r_t=b-Ax_t=Ae_t. \label{eq:problem}
\end{equation}
The deployment interface exposes $(a,r_t)$ and matrix-free products $Av$.
Our primary metric is relative solution error, called \emph{field error}
below,
$E_2=\|u-x_t\|_2/\|u\|_2$. We also report relative energy error
$E_A=\sqrt{e_t^\top Ae_t/(u^\top Au)}$ and relative residual
$E_R=\|r_t\|_2/\|b\|_2$. We count one \emph{operator product} whenever the
solver requests $Av$ for a new $v$, including the one that forms $r_0$; network
inference is timed separately. Each
learned correction requests one new product $Ap_t$, so an eight-product learned
rollout is the initial residual plus seven learned corrections; counts reported
after the initial residual exclude the common first product. Exact targets are used only to evaluate $E_2$ and $E_A$, never by
either training objective. Appendix~\ref{app:training} details the online and
offline product accounting and the operator-access setting.

\paragraph{Learned conjugate directions.}
Our comparator adapts the released DCDM architecture and objective to the 2D
operators in this study. Given $(a,r_t)$, a CNN predicts a full-field direction
$d_t$. Full-memory deployment removes its $A$-projection onto every cached
direction, giving $p_t$, requests $Ap_t$, and takes the exact line minimizer
\begin{equation}
 \alpha_t=\frac{p_t^\top r_t}{p_t^\top Ap_t},\qquad
 x_{t+1}=x_t+\alpha_tp_t,\qquad
 r_{t+1}=r_t-\alpha_tAp_t. \label{eq:dcdm_step}
\end{equation}
The released-style recurrence retains two recent pairs; our stronger comparator
retains every $(p_j,Ap_j)$. Cached products make orthogonalization free in
operator products, at $O(tn)$ vector storage and work after $t$ steps for $n$
unknowns. We
retrain the released architecture for each operator and call it Residual-DCDM
rather than an unchanged released checkpoint.

\section{Energy training for learned conjugate directions}

Let $d_\psi=f_\psi(a,r)$ be the raw output of the convolutional direction
network used by DCDM, and let $p_\psi$ be its $A$-orthogonal projection against
the cached directions (Appendix~\ref{app:training}, Eq.~\ref{eq:projection}). Both objectives are evaluated on this
same deployed direction $p_\psi$, and gradients pass through the projection.

\subsection{Exact energy decrease}\label{sec:energy_decrease}
The Residual-DCDM baseline minimizes the post-line-step residual ratio
\begin{equation}
 \mathcal L_{\rm R}(p;r)=
 \frac{\|r-\alpha(p)Ap\|_2^2}{\|r\|_2^2},\qquad
 \alpha(p)=\frac{p^\top r}{p^\top Ap}. \label{eq:residual_loss}
\end{equation}
This is the released DCDM loss, adapted to our operators.

For an SPD operator, define the energy decrease obtained by an exact line
search along $p$ as
\begin{equation}
 \Delta_A(p;r)=\frac{(p^\top r)^2}{p^\top Ap}. \label{eq:decrease}
\end{equation}
Equivalently, it is the decrease in squared $A^{-1}$ residual norm:
$\|r\|_{A^{-1}}^2-\|r-\alpha Ap\|_{A^{-1}}^2=\Delta_A(p;r)$.
By Cauchy--Schwarz in the $A$-inner product,
$\Delta_A(p;r)\leq r^\top A^{-1}r=\|e\|_A^2$, with equality precisely when
$p\propto A^{-1}r=e$. Thus the solution-free objective targets the exact
error direction up to scale, while weighting spectral error by $\lambda_i$
rather than the residual objective's $\lambda_i^2$.

The exact relative post-step energy objective is
\begin{equation}
 \frac{\|r-\alpha(p)Ap\|_{A^{-1}}^2}{\|r\|_{A^{-1}}^2}
 =1-\frac{\Delta_A(p;r)}{r^\top A^{-1}r}. \label{eq:exact_relative_energy}
\end{equation}
Its denominator $r^\top A^{-1}r=e^\top Ae$ is unavailable without a solve.

\paragraph{What differs between the losses.}
The objectives have the same unconstrained global solution: if the network
could emit a projected direction $p=e=A^{-1}r$ for every training state, the exact line step would solve the
system and make either loss optimal. The distinction appears under shared
finite capacity and finite optimization. The residual loss is also a hybrid: it
takes the energy-optimal (CG) step length and then measures the residual,
unlike conjugate-residual or MINRES methods, which use the minimal-residual step
\citep{Saad2003IterativeMF}. After an energy-optimal step the residual can grow
while the error shrinks: for $A=\operatorname{diag}(1,100)$, $r=(1,1)$, and
$p=(1,0.1)$, squared energy error drops 60\% and squared $L^2$ error about 80\%,
while the squared residual norm rises from 2 to 20.45. The energy decrease
$\Delta_A$ is exactly what the shared exact line step maximizes along $p$
\citep{Hestenes1952MethodsOC}, so the residual loss scores a step by a criterion
the step does not optimize. Concretely, because $r-\alpha_{\rm MR}Ap\perp Ap$ with
$\alpha_{\rm MR}=r^\top Ap/\|Ap\|_2^2$, the residual loss splits into the relative
squared residual left by the minimal-residual step along $p$ and a step-overshoot
penalty $(\alpha(p)-\alpha_{\rm MR})^2\|Ap\|_2^2/\|r\|_2^2$; Section~\ref{sec:controls}
tests how much of the energy loss's advantage this penalty accounts for.

\paragraph{Remark 1 (single-mode priority).}
For $e=\sum_i c_i\phi_i$, an exact line step along $\phi_i$ has length $c_i$
(since $\phi_i^\top r=\lambda_i c_i$ and $\phi_i^\top A\phi_i=\lambda_i$) and
decreases squared field, energy, and residual errors by $c_i^2$,
$\lambda_i c_i^2$, and $\lambda_i^2c_i^2$. Residual geometry therefore assigns
an extra factor $\lambda_i$ when choosing among imperfect mode corrections; this
is a priority statement for restricted candidates, not a dominance result.

\subsection{Coarse normalizer}\label{sec:normalizer}
Because the denominator of Equation~\ref{eq:exact_relative_energy} requires a
solve, we instead choose a fixed coarse basis $V$ of 32 sine modes and form
$G=V^\top AV$, $g=V^\top r$, and
$Z=Z_{32}=g^\top G^{-1}g$. This is the energy captured by the Galerkin correction in
$\operatorname{span}(V)$, that is, the error energy visible on the coarse
space; for $V$ of full column rank and $g\ne0$, $0<Z\leq r^\top A^{-1}r$, a
computable lower bound on the total error energy. Equivalently, $Z$ is the
largest energy decrease of a single step within $\operatorname{span}(V)$, so the
loss measures how much the learned step improves on the best coarse step.
\method{} minimizes
\begin{equation}
 \mathcal L_{\rm E}(\psi)=1-
 \frac{\Delta_A(p_\psi;r)}{Z}. \label{eq:energy_loss}
\end{equation}
The denominator is constant with respect to the predicted direction and
induces inverse-$Z$ state weighting; it does not restrict the dense output to
$V$. The numerator can exceed $Z$, so the loss is bounded below by
$1-r^\top A^{-1}r/Z$, which tends to $-\infty$ as the captured fraction
$Z/(r^\top A^{-1}r)$ tends to zero.
Appendix~\ref{app:training} proves the bound and specifies the numerical
safeguards. Both objectives request one $Ap$ per training state (plus, for
$Z$, a Gram matrix $G$ formed once per operator offline), and neither reads a
solution or error label. Because $\Delta_A$ is scale invariant, the line search
sets the deployed magnitude.

We write \method{}~($Z$) when another normalizer $Z$ replaces $Z_{32}$. The
generic alternative $Z_{\rm SD}=(r^\top r)^2/(r^\top Ar)$ is the exact energy
decrease of one steepest-descent step, the best step within
$\operatorname{span}\{r\}$; it needs no coarse space but carries no
coarse spectral information. Appendix Table~\ref{tab:normalizers} compares
the normalizers used in this paper and their costs.

\paragraph{Two coupled ingredients.}
The loss makes two choices. Within a state, the numerator rewards the exact
energy decrease $\Delta_A$ produced by a direction (\emph{objective geometry}).
Across states, division by $Z$ determines how strongly each state's reward
influences the shared network (\emph{state weighting}). The same predicted
direction can therefore receive different training emphasis when the
normalizer changes.

\subsection{Training on solver states}\label{sec:training_states}
The loss applies to any differentiable direction network $f_\psi$; both primary
arms use the same DCDM-style CNN (Appendix~\ref{app:training}), and we test an FNO
separately. Our primary models train on the same fixed mixture of recurrent states from
residual- and energy-trained trajectories at depths 0--6. This is state
matching, not unrolled optimization: each stored state contains its cached
history, and gradients traverse the projection of only the new raw direction.
At every step the new raw direction is $A$-orthogonalized against all cached
directions using cached products, so the projection needs no new call to $A$
and is identical for the two losses. Since exact line steps
keep the residual orthogonal to the cached directions, the projection preserves
$p^\top r$ and does not increase $p^\top Ap$, so it cannot reduce the
obtainable energy decrease $\Delta_A$ (Appendix~\ref{app:training}).

\section{Relation to prior work}

\paragraph{Closest objective comparisons.}
DCDM predicts solution-free full-field directions and takes exact line steps
\citep{Kaneda2023DCDM}. We adapt its direction architecture and exact-step
construction, then give both paired arms the same strengthened full-memory
recurrence; only their training loss differs.
FCG-NO trains a nonlinear flexible-CG preconditioner on Krylov residuals and
finds that a solution-supervised relative $A$-error loss beats supervised
$L^2$ \citep{Rudikov2024NeuralOM}. CGiNS likewise finds that label-free
minimum-potential-energy training of a 3D preconditioned conjugate-gradient
(PCG) initializer beats a PDE-residual
loss \citep{Xing2025PCGIN}. Prior work therefore motivates energy-aware
training, but does not isolate a solution-free normalized exact-step objective
inside a matched recurrent-state learned-direction solver or connect the resulting
corrections to verified numerical operator eigenmodes; this paper does both.

\paragraph{Learned iterative solvers.}
HyDEA alternates approximate-inverse DeepONet directions with CG
\citep{Bai2025HybridDL}; UNO-CG, NPO, learned two-level methods, and neural
incomplete factorizations learn reusable preconditioners
\citep{Herb2025AcceleratingCG,Li2025NeuralPO,Melchers2026WhenCA,Hausner2023NeuralIF}.
Other work differentiates through flexible GMRES (FGMRES), inserts an FNO into nonlinear CG, or
trains residual-conditioned policies with reconstruction labels
\citep{Dimola2025NeuralPV,Wu2025AFourierNO,Jiang2026ErrorConditionedNS}; see also
\citet{Li2023LearningPF} and \citet{Hsieh2019LearningNP}.
With full memory, our learned recurrence is a flexible conjugate-gradient method
whose preconditioner is a nonlinear network \citep{Notay2000FlexibleCG}. In
contrast to the works above, both of our arms use no solution labels, make the
same nonlinear direction call at every step, preserve full-memory conjugacy, and
differ only in one-step residual versus energy-decrease training.

\paragraph{Global-mode correction.}
Classical multigrid and deflation already target slow global modes
\citep{Nicolaides1987DeflationOC,Saad1999ADV,Tang2009ComparisonOT}. Neural variants learn prolongation,
low-frequency corrections, invariant subspaces, or reduced bases
\citep{Greenfeld2019LearningTO,Luz2020LearningAM,Kopanicakova2024DeepOnetBP,Luo2024NeuralKI,Zheng2025ReBaNORB}.
Coarse spaces can also be learned with a solution-label-free Rayleigh-quotient
objective \citep{AkbarianBafghi2026CoarseSpaces}; here, a fixed coarse space
instead normalizes the learned-direction loss.
Residual correctors and warm-start hybrids instead learn around a neural
solution map \citep{Cao2022ResidualbasedEC,Jha2023ResidualbasedEC,Zhang2024HINTS,Eshaghi2025NOWSNO}.
For time-dependent problems, predictor training targets also affect the
accuracy of neural forecasts refined by numerical correction steps
\citep{AkbarianBafghi2025PredictionsCorrections}.
Deflated or two-level CG with the same 32 modes and AMG are the natural
classical alternatives (Section~\ref{sec:cost}; Appendix~\ref{app:robustness} reports a known-stencil 32-mode correction).

\section{Experiments}\label{sec:experiments}

\paragraph{Setup at a glance.}
Two 2D families (Darcy and screened Poisson, $64^2$; 1,000 Darcy fields, 96 screened coefficient
identities in four strata) carry the controlled comparison; each loss is trained with three paired
seeds on the same states, and checkpoints are selected on validation data.
The primary 2D comparison uses eight operator products (seven learned
corrections) and four equally weighted warm-start cells. Fresh test sets
generated after the checkpoints and analysis were fixed check the main
result (Section~\ref{sec:main}). Section~\ref{sec:controls} isolates the
objective and the normalizer; Section~\ref{sec:boundary} tests transfer
(resolution, 3D operators, linear elasticity); Section~\ref{sec:cost} compares
cost with classical solvers. Table~\ref{tab:overview} gives the main
endpoints.

\begin{table}[t]
\centering
\caption{Relative errors after eight operator products for validation-selected
matched recurrent-state models. Validation selects seed 812 for both Darcy
losses, residual seed 822 and energy seed 823 for screened Poisson. Values use
the full evaluation populations and the balancing described in the setup:
four warm-start cells for Darcy and four strata for screened Poisson. These
are selected-model endpoints; same-seed comparisons appear in
Section~\ref{sec:main}.}
\label{tab:overview}
\small
\begin{tabular}{llrrr}
\toprule
Problem & Loss & Field & Energy & Residual \\
\midrule
Darcy & Residual-DCDM & $6.43\times10^{-6}$ & $1.84\times10^{-5}$ & $1.40\times10^{-4}$ \\
Darcy & \method{} & $6.57\times10^{-7}$ & $2.69\times10^{-6}$ & $4.24\times10^{-5}$ \\
Screened Poisson & Residual-DCDM & $6.43\times10^{-9}$ & $2.71\times10^{-9}$ & $1.73\times10^{-9}$ \\
Screened Poisson & \method{} & $6.88\times10^{-10}$ & $4.01\times10^{-10}$ & $5.23\times10^{-10}$ \\
\bottomrule
\end{tabular}
\vspace{-3mm}
\end{table}

\paragraph{Darcy.}
We form an SPD discretization of $-\nabla\!\cdot(a(x)\nabla u)=1$ on public
piecewise-constant coefficient masks \citep{Li2020FourierNO}. Development fields
come from \texttt{darcy\_train\_64.pt} (NeuralOperator $64\times64$ release); the
1,000 evaluation fields are the first 1,000 of
\texttt{piececonst\_r421\_N1024\_smooth2.mat}, subsampled to $64\times64$. No
evaluation field matches a development field (sources in
Appendix~\ref{app:estimand}). Evaluation crosses every coefficient with 16
independently trained FNO/U-Net warm-start models, grouped into four equally
weighted warm-start cells (combinations of architecture and data root)
\citep{Takamoto2022PDEBENCHAE}.

\paragraph{Screened Poisson.}
$[-\Delta_h+25+100m(x)]u=f$, using NeuralOperator Darcy masks for $m$
and IN/OUT forcing fields from the convolutional neural operator (CNO) release
\citep{Li2020FourierNO,Alaifari2023ConvolutionalNO}.
Disjoint development and test populations form four balanced strata crossing
in/out forcing with FNO/U-Net warm starts.

\paragraph{3D extensions.}
We test scale and operator variation. The first uses the DCDM
authors' public $64^3$ pressure systems, whose held-out right-hand sides share
two simulation operators \citep{Kaneda2023DCDM}; the second
constructs distinct $32^3$ conductivity operators from public ModelNet10
meshes, with categories disjoint across splits \citep{Wu20143DSA}. The latter
evaluates five paired seeds on 47 held-out operators.

\paragraph{Comparators and evaluation.}
Paired networks share initialization, training states and order,
optimizer, recurrence, and evaluator; each loss selects its own checkpoint by
held-out objective without test targets. Primary 2D paired intervals resample shared test instances and condition on
the trained networks; the estimand is the effect of replacing
Equation~\ref{eq:residual_loss} by Equation~\ref{eq:energy_loss} under this
recipe (Appendices~\ref{app:training} and~\ref{app:estimand}).

\subsection{The loss effect under matched recurrent states}\label{sec:main}

\begin{figure*}[t]
\centering
\includegraphics[width=\textwidth]{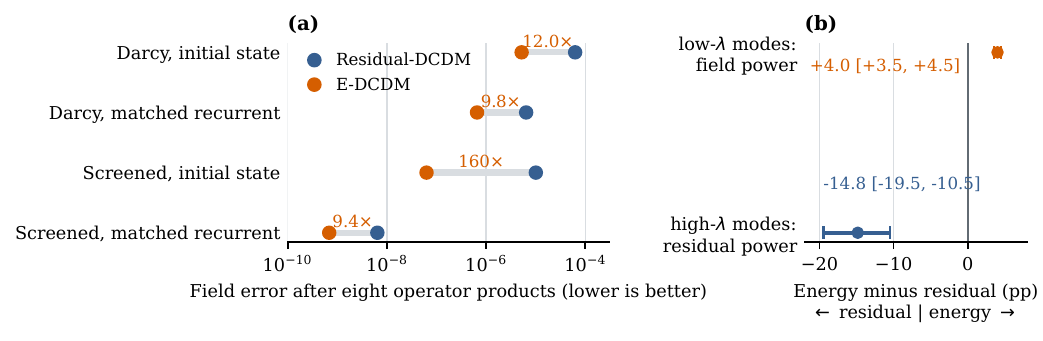}
\vspace{-6mm}
\caption{Matched recurrent states narrow but preserve the loss gap, and verified numerical Darcy
eigenmodes show the predicted trade. \textbf{(a)} Complete losses within each state
condition at the eight-product budget (validation-selected checkpoints; same-seed
ratios in Section~\ref{sec:main}). \textbf{(b)} Difference in selected-mode power
removed, energy minus residual geometry, in percentage points (pp); bars are 95\%
intervals clustered by 40 validation instances (construction in
Section~\ref{sec:controls} and Appendix~\ref{app:mechanism}).}
\label{fig:core_evidence}
\end{figure*}

Figure~\ref{fig:core_evidence}a compares initial-state and matched recurrent-state
training. The matched condition gives both losses identical states and cached
histories; relative to initial-state training, it also doubles the training
states and updates. Both losses improve. For the validation-selected models in
Table~\ref{tab:overview}, Residual-DCDM's field error divided by \method{}'s is
$9.8$ on Darcy and $9.4$ on screened Poisson. The screened-Poisson comparison
uses different validation-selected seeds for the two losses. Every instance,
warm-start model, and balanced stratum favors \method{} in these original
evaluations (Appendix~\ref{app:estimand}).

To examine training variation, we also compare each CNN with the other loss
trained from the same initialization seed. Across the three pairs, the
field-error gain is $8.3$--$9.8$ on Darcy (geometric mean $9.2$) and
$6.6$--$8.9$ on screened Poisson (geometric mean $7.3$). The advantage therefore
persists across all tested paired seeds. Instance-level intervals condition on
the trained networks and do not include this training variation.

\paragraph{Fresh test sets.}
Because the original evaluation sets informed development, we fixed the
checkpoints, solver, metrics, and analysis before generating fresh data.
We report \method{}/Residual-DCDM field-error ratios (lower is better).
On 256 new Darcy masks, the three same-seed ratios after eight products are
$0.120$, $0.098$, and $0.098$ (selected-seed interval $[0.093,0.104]$);
all 16 warm-start networks favor \method{} for every seed.
On 128 unused screened-Poisson masks with new forcings, the selected pair gives
$0.096$ $[0.092,0.101]$, versus $0.11$--$0.14$ for same-seed pairs;
all 512 inputs favor \method{} for the selected pair. Its already tiny absolute
errors make this a ranking check, not a practical accuracy claim. These tests
do not erase the development history. Appendix~\ref{app:rebuttal} gives the
hashed manifests, per-seed results, and generator and record-keeping caveats.

\paragraph{Optimizer and architecture controls.}
The primary recipe uses Adam at $10^{-4}$ with clipping. In a post hoc
screened-Poisson sweep, both losses select $10^{-3}$ without clipping from nine
configurations (grid extended once), using their own validation objectives.
Same-seed gains remain $3.3$--$5.4$; all nine configurations favor \method{}
on every seed. Darcy was not tuned; transferred settings give $7.8$--$9.0$
(Appendix~\ref{app:robustness}). Replacing the CNN with the official
NeuralOperator FNO also preserves the ranking for every instance and warm-start
cell, although both losses have substantially larger errors
(Appendix~\ref{app:paired_audits}).

\paragraph{Rollouts.} All three errors decline at every product; \method{} has lower
field and energy error throughout, but up to 25\% higher residual error through
product three (Darcy) or four (screened Poisson), and lower afterwards
(Figure~\ref{fig:objective_trajectories}).

\subsection{Why the loss matters: spectral priorities and the normalizer}\label{sec:controls}

\paragraph{Numerical eigenmodes support the priority described in Remark~1.}
We compute verified extremal eigenvectors of the variable-coefficient Darcy
operators on validation states. Three comparisons pair initialization seeds and
apply the same additional inverse-$Z$ weighting. The residual objective retains
its own per-state $\|r\|_2^2$ denominator, so the comparison does not remove
every normalization difference. Figure~\ref{fig:core_evidence}b measures
\emph{field power} as the sum of $c_i^2$ over selected modes and
\emph{residual power} as the corresponding sum of $\lambda_i^2c_i^2$.
After averaging seeds, all 28 architecture/source/depth strata favor energy
geometry for low-mode field removal, whereas 25 favor residual geometry for
high-mode residual removal. Every paired seed agrees in both directions.
Appendix~\ref{app:mechanism} gives the numerical verification and strata;
Appendix~\ref{app:robustness} gives the fixed-sine control.

\paragraph{The complete loss combines energy geometry and coarse weighting.}
We compare residual and energy objectives with and without additional
inverse-$Z$ weighting on the same matched recurrent states. All cells use
RMS-normalized residuals. Consequently, the energy cell called ``uniform''
still weights the raw energy decrease by $1/\|r\|_2^2$; the residual cells retain
their normalized post-step residual loss. ``Uniform'' means no additional
inverse-$Z$ weighting, not the absence of all residual-dependent normalization
(Appendix~\ref{app:mechanism}, Equation~\ref{eq:factorial_losses}).

\begin{figure}[t]
\centering
\includegraphics[width=\linewidth]{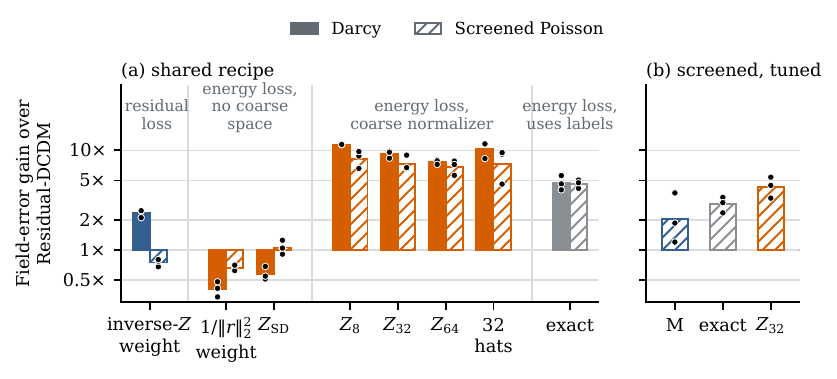}
\vspace{-5mm}
\caption{Among solution-free losses, only the energy loss with a coarse normalizer
beats Residual-DCDM on both PDEs, and under matched states it also beats the
solution-supervised exact normalizer $r^\top A^{-1}r$. Bars: field-error gain over
Residual-DCDM after eight products (its error divided by the model's; geometric mean
over three seeds; higher is better); dots: individual seeds, each against its
same-seed Residual-DCDM; dashed line: equal error. Blue: residual loss; orange:
energy loss; grey: uses solution labels. \textbf{(a)} Shared recipe; $Z_{32}$ is
\method{}; raw scaling (mean-matched in Appendix~\ref{app:normalizer_sensitivity}).
\textbf{(b)} Screened Poisson, each loss at its own tuned configuration, against tuned
Residual-DCDM; M is the step-overshoot control (the residual loss without its
overshoot penalty).}
\label{fig:loss_ingredients}
\vspace{-3mm}
\end{figure}

Neither isolated change improves field error on both PDEs
(Figure~\ref{fig:loss_ingredients}a). Energy geometry with
$1/\|r\|_2^2$ weighting is worse than Residual-DCDM on both; additional
inverse-$Z$ weighting of the residual loss helps Darcy but hurts screened
Poisson. The complete \method{} loss improves both. Within each seed, the
multiplicative field-error interaction is $0.100$--$0.107$ on Darcy and
$0.064$--$0.072$ on screened Poisson; values below one indicate a
combination-specific gain. These controls support the complete loss, rather
than energy geometry with arbitrary weighting. The appendix gives the cell
values, per-seed checks, and energy and residual errors.

A step-overshoot control removes the mismatch between the residual objective
and the deployed energy step, but explains only part of the field-error gap;
\method{} still wins on every seed (Appendix~\ref{app:overshoot}).

\paragraph{Which normalizers work in the 2D study?}
In the original 8/32/64-sine-mode and 32-local-hat comparison, every tested
coarse Galerkin normalizer improves field error over the same-seed
Residual-DCDM on every seed of both PDEs. The minimum gain is $4.59$ across these comparisons, a post hoc
summary. In contrast, the coarse-free $Z_{\rm SD}$ is worse on every Darcy
seed and mixed on screened Poisson (Figure~\ref{fig:loss_ingredients}a).

Coarse normalization does more than approximate the unavailable exact
normalizer. Under matched recurrent states, the solution-supervised
$r^\top A^{-1}r$ improves on Residual-DCDM but trails $Z_{32}$ on every seed,
including separately tuned screened-Poisson comparisons
(Figure~\ref{fig:loss_ingredients}b). With warm starts alone, this ranking
reverses on screened Poisson. Appendix~\ref{app:mechanism} gives the per-seed
ratios and optimization controls.

Basis size and family also matter. Relative to $Z_{32}$, $Z_8$ lowers field
error on every seed of both PDEs, whereas $Z_{64}$ is worse on every Darcy
seed. Matching the training mean of the nominal inverse weights preserves
these conclusions. A 32-function local-hat basis is not equivalent to sine-32
(Appendix~\ref{app:normalizer_sensitivity}). We retain $Z_{32}$ as the primary
configuration because the advantage of $Z_8$ was identified in this later
comparison.

\paragraph{How should a normalizer be selected on a new problem?}
Our empirical procedure evaluates nine normalizer/scale candidates with three
seeds each at the target grid and selects the lowest median development field
error after eight products. It requires solved development cases, although
evaluating the training loss itself requires no solution labels. On a new
$128^2$ Darcy test, this procedure reduces field error by a further 8\%.
The choice made at $64^2$ did not transfer to $128^2$ in this study;
recalibration at the target grid was necessary for this result. Without development solutions, sine-32 is a tested default only for
the two rectangular-grid families studied here.

Additional post hoc controls on fresh masks find that four smooth sine modes
give similar or lower observed median field error than sine-32, whereas one
mode is less reliable. Group-level reweighting recovers about two thirds of the
Darcy log gap between coarse-free and sine-32 training, but per-state weighting
remains better by factors of $2.6$ on Darcy and $1.8$ on screened Poisson.
Appendix~\ref{app:normalizer_selection} gives the candidates, chronology,
per-seed controls, and resolution-transfer failure.

\subsection{Extensions and transfer limits}\label{sec:boundary}

The 3D and elasticity studies train models for their respective operator
families. They test the energy objective beyond the primary 2D setting;
they do not transfer one pretrained 2D solver across PDE families. The
resolution study instead evaluates fixed $64^2$ checkpoints on finer grids.

\paragraph{Independent 3D operators.}
Both primary 3D studies use the energy loss with $Z_{\rm SD}$, rather than the
2D sine normalizer. On 47 ModelNet10-derived conductivity operators from unseen
categories, energy training reduces category-balanced one-step field error by
a factor of $1.8$ (operator-bootstrap 95\% interval $[1.7,1.9]$). Every operator
and all five paired seeds improve. The solver also reaches residual tolerance
in fewer operator products, excluding inference cost, although its one-step
residual error is $1.38$ times higher (Figure~\ref{fig:modelnet3d}).

An exploratory follow-up uses a Galerkin normalizer on 64 local hats. It reduces
one-step field error by a further 7\% (ratio $0.930$, interval
$[0.908,0.951]$; improvements on 41 of 47 operators). This follow-up was
specified after the primary 3D results, with a rule that it would enter the
paper only if favorable; its outputs are included in the supplement regardless. Coarse weighting
is therefore incremental in this 3D comparison. A shared-operator $64^3$
pressure test also improves field error and time to tolerance while worsening
the immediate residual on every seed (Appendix~\ref{app:modelnet3d}).
These results do not validate the 2D sine normalizer: $Z_{\rm SD}$ did not
reproduce its gains in 2D, and training-state weight spread alone does not
predict when coarse weighting is needed (Appendix~\ref{app:rebuttal}).

\paragraph{Zero-shot resolution transfer.}
Fixed $64^2$ checkpoints, initial-state or matched, retain lower field and
energy error at $128^2$ and $256^2$ but have higher residual error
(Figure~\ref{fig:resolution_boundary}). Absolute errors rise sharply, so only
the ranking transfers. A $256^2$ frequency audit finds more low-frequency field
error removed but more high-frequency residual remaining. Training at $128^2$
makes \method{} better on all three metrics, but also changes state coverage
(Appendix~\ref{app:boundaries}).

\paragraph{Linear elasticity.}
We also train a graph network on static SPD linear elasticity using public
SEAT2D-GNN meshes and a 12-function polynomial coarse normalizer
\citep{Matray2025SEAT}. On 174 held-out cases in 29 geometry groups, the
field-error ratio \method{}/Residual-DCDM after seven corrections is
$0.085$ $[0.079,0.091]$; every seed favors \method{} in all 29 groups.
The relative field-error values are 0.0855 and 1.010, respectively. The residual-trained
comparator remains weak in field error after a development-selected optimizer
sweep and longer training. Appendix~\ref{app:elasticity} reports the classical
baselines with their respective operator-product and V-cycle budgets.

The gain is metric-specific. \method{}'s true residual is 1.13 times its
initial value, compared with 0.37--0.41 for Residual-DCDM. On new 45-degree loads
for the same operators, the field-error ratio increases to 0.58 and the residual
grows to 2.6 times its initial value. Coarse weighting improves field error by
only 4\% on the original loads and gives no gain on the new loads. These post
hoc tests support an objective effect, but not a generally competitive solver
or a transferable coarse-space rule.

\paragraph{Contrast and other checks.}
Without retraining (initial-state checkpoints), \method{} remains favorable when
Darcy contrast doubles to eight, but both learned solvers fail at 100:1 contrast,
with energy training worse. Further checks are in
Appendices~\ref{app:mechanism}--\ref{app:robustness}.

\subsection{Cost and access boundary}\label{sec:cost}

Each learned correction uses one CNN call, cached orthogonalization, and one
operator product. Table~\ref{tab:cost_main} separates products to field error
$10^{-3}$ from batch-32 milliseconds to residual $10^{-3}$; the Krylov
reference is selected separately for each criterion.
We time \method{}, Residual-DCDM, and CG/Jacobi-PCG with zero/neural warm starts
on the same 32 cases per setting (Darcy $64^2$/$128^2$ and screened Poisson
$64^2$). The $128^2$ models are trained at that grid. Batch-32 timings use a fixed
budget at which half the cases reach the target; batch-1 timings stop each case,
checking every product. Warm-start inference is included; upload, checkpoint
loading, and screened input normalization are excluded
(Appendix~\ref{app:rebuttal}).

To residual $10^{-3}$, \method{} is faster per case on both $64^2$ settings
at batch 32 and all three at batch 1. Darcy $128^2$ batch-32 times are close
(7.79 versus 8.14~ms). At eight products, it is more accurate but 2.2--5.3 times
slower than warm-start Jacobi-PCG; the two learned losses have nearly equal
cost per product. A CNN call uses about $1.5\times10^4$ times the FLOPs of one
2D stencil product (Table~\ref{tab:flops}), but this is not a latency ratio:
launch overhead and execution efficiency affect runtime. Fewer operator calls
therefore need not mean less computation or shorter runtime.

\begin{table}[t]
\centering
\caption{Accuracy and runtime on the same 32 cases per setting. Left: the first
budget at which 16 cases reach field error $10^{-3}$; all cases eventually
reach it. Learned and Krylov budgets count operator products, whereas AMG
budgets count V-cycles and are not directly comparable. The field-count
Krylov reference minimizes products over CG/Jacobi-PCG with zero/neural warm
starts. Right: batch-32 milliseconds per case to residual $10^{-3}$, using
the fastest measured Krylov reference. Both references are selected after
measurement.}
\label{tab:cost_main}
\small
\begin{tabular}{@{}lcccccc@{}}
\toprule
& \multicolumn{3}{c}{\shortstack{Operator products\\Field error $10^{-3}$}}
& \multicolumn{1}{c}{\shortstack{V-cycles\\Field error $10^{-3}$}}
& \multicolumn{2}{c}{\shortstack{Time (ms)\\Residual $10^{-3}$}} \\
\cmidrule(lr){2-4}\cmidrule(lr){5-5}\cmidrule(lr){6-7}
Setting & \method{} & Residual & Min. Krylov & AMG & \method{} & Fastest Krylov \\
\midrule
Darcy $64^2$ & 5 & 6 & 90 & 5 & 1.27 & 2.37 \\
Darcy $128^2$ & 8 & 13 & 183 & 5 & 7.79 & 8.14 \\
Screened $64^2$ & 3 & 3 & 50 & 4 & 0.49 & 0.77 \\
\bottomrule
\end{tabular}
\vspace{-3mm}
\end{table}

A post hoc 32-product extension favored \method{} at every tolerance in both families, by a full product per seed only on Darcy (Appendix~\ref{app:work_accuracy}).

AMG is outside the product-count comparison because a V-cycle is not one $Av$
and its timing uses a different CPU access path. With the assembled matrix, CPU
AMG brings every Darcy $128^2$ case to field error $10^{-3}$ within six V-cycles
(mean $2.53\times10^{-5}$ after eight, versus $1.40\times10^{-3}$ after eight
\method{} products), and reaches \method{}'s elasticity error in eight V-cycles.
These data show no advantage over AMG when the assembled matrix is available.
We have not tested geometric multigrid or sparse direct solvers. The coefficient
field determines the stencil here, so a product budget is not a work bound or a
reason to exclude those baselines.

\paragraph{Training cost.}
Replaying state generation and three trainings per objective on one Quadro RTX
8000 gives nearly equal correction-training cost. Conservatively charging the
entire shared build and coarse Gram construction to \method{} makes one model
cost 1.01 times Residual-DCDM on Darcy and 1.02 times on screened Poisson.
Shared warm-start training and data setup are excluded from both; choosing the
normalizer adds candidate trainings and development solves
(Appendix~\ref{app:training_cost}).
\vspace{-1mm}

\section{Discussion and limitations}\label{sec:discussion}
\vspace{-1mm}

\paragraph{When to use the energy objective.}
The choice should follow the quantity that matters downstream. If field or energy
accuracy is the target and slowly varying error is costly, both 2D families and the
3D operators (with $Z_{\rm SD}$) favor energy training; if the stopping criterion is residual norm,
especially under a resolution shift, residual training can remove high-frequency
residual faster (Appendix~\ref{app:boundaries}). The most transferable
lesson is diagnostic: report field, energy, and residual error together, match the
recurrent-state distribution, and inspect which spectral components each
correction removes.
\vspace{-2mm}
\paragraph{Limitations.}
\emph{Study design.} The main method, matched comparison, and most controls
were developed after results on the original evaluation sets were available.
Fresh tests use fixed checkpoints and analyses but do not erase that history;
post hoc sweeps and load-transfer tests remain exploratory. Intervals generally
condition on trained networks; paired seeds separately assess training
variation. Optimizer tuning covers screened Poisson, with its settings
transferred to Darcy. Training states are fixed, and a learned
conjugate-residual solver is not tested.

\emph{Normalizer and generalization.} Coarse-space selection remains empirical.
The 2D sine basis requires a rectangular grid. The 3D studies use $Z_{\rm SD}$
or local hats, and elasticity uses a polynomial basis on unstructured meshes;
neither validates transfer of sine-32. The 3D evidence covers two shared
pressure operators and a synthetic $32^3$ conductivity family with two held-out
categories. Coarse weighting adds little in elasticity and no measurable gain
on its new loads; its residual-trained comparator is weak in field error.
Nonsymmetric, nonlinear, and industrial-scale systems remain untested.

\emph{Practical use.} Lower field error can coincide with a growing residual,
so the desired accuracy metric and stopping rule must be considered together.
The elasticity stopping study is post hoc. Some reported absolute errors are
already tiny, timings cover three 2D settings on one GPU, and the results
establish no general wall-clock or AMG advantage.
\vspace{-2mm}

\paragraph{Conclusion.}
Changing the training loss changes which error modes a learned
conjugate-direction solver corrects. Coarse-normalized energy decrease lowers
field error in matched 2D tests and fresh-data checks, while numerical eigenmodes
and weighting controls separate two contributing effects. Extensions to 3D and
elasticity reinforce the distinction between solution and residual accuracy.
The appropriate normalizer and the practical cost advantage remain properties
of the tested problem and training distribution.

\subsection*{AI use statement}

We used generative AI tools to help develop theoretical and conceptual ideas, formulate and assist with mathematical claims and proofs, refine hypotheses, design experiments, implement methods, generate synthetic 3D operators, prepare public datasets, and interpret results. Translation and qualitative or thematic data analysis were not applicable. We also used generative AI for brainstorming and literature discovery, suggesting experimental parameters, writing and editing code, creating and refining scientific figures (including the schematic layout of Figure~\ref{fig:method_overview}; its heatmaps are real model outputs), drafting and editing text, suggesting paper structure, and formatting references. We reviewed all AI-assisted work. Key mathematical identities were numerically checked. The primary 2D implementation and datasets support training and evaluation, while the accompanying supplement provides per-case results or recorded summaries for the auxiliary studies, with replay limits identified in its README. Protocol records distinguish analyses fixed before scoring from post hoc analyses, and citations were checked against primary sources. We take responsibility for the final content of this work.

\subsection*{Ethics statement}

This work uses only public numerical datasets and synthetic operators derived from
public geometry; it involves no human subjects, personal data, or sensitive
content. Its contribution is a training objective for general-purpose linear
solvers, and we are not aware of specific harmful applications beyond those of
numerical simulation in general. Post hoc analyses and the one conditionally
reported follow-up are identified in Appendix~\ref{app:estimand}, and their outputs
are included in the accompanying supplementary material regardless of outcome.

\subsection*{Reproducibility statement}

The reference implementation is maintained at
\url{https://github.com/rezaakb/E-DCDM}; the corresponding primary 2D datasets
and checkpoints are at \url{https://huggingface.co/datasets/rezaakb/E-DCDM}.
The curated release contains the shared recurrent training/validation states
with aligned operators, development and test PDE inputs, reference solutions,
warm-start predictions, identity splits, and 12 tensor-only CNN checkpoints.
It provides commands for training from the fixed states, evaluating the models,
regenerating reference targets, and summarizing the original saved metrics.
Reference solutions support evaluation and development-based normalizer
selection; the proposed training loss does not read them. Dataset versions and
file hashes are pinned in the code's asset manifest, and source-specific license
and transformation notices accompany the data.

The accompanying supplement provides the rebuttal studies: fresh-data tests,
normalizer selection and reweighting, 3D multi-step summaries, elasticity, and
training/deployment cost records. Its top-level README maps results to the
supplied arrays, protocols, and verification commands and distinguishes
reaggregation from inference replay or rerunning measurements. Some full
replays require upstream models or prepared inputs not packaged in the
supplement. The curated repositories support the primary 2D comparison;
they do not reproduce every auxiliary experiment or regenerate all upstream
warm-start networks. Historical development archives are maintained separately.

\bibliography{references}
\bibliographystyle{iclr2027_conference}

\appendix
\section{Reproducibility details and additional controls}
\label{app:additional}

Appendix~\ref{app:training} gives models, training, cost accounting, and the
projection; Appendix~\ref{app:estimand} the estimand, uncertainty, and protocol
chronology; Appendix~\ref{app:modelnet3d} the 3D construction and the shared-operator
pressure audit;
Appendix~\ref{app:paired_audits} per-seed and trajectory audits;
Appendix~\ref{app:mechanism} the mechanism controls (eigenmodes, factorial,
supervised reference); Appendix~\ref{app:normalizer_sensitivity} the
normalizer sensitivity; Appendix~\ref{app:boundaries} transfer and failure
boundaries; and Appendix~\ref{app:robustness} robustness checks and classical
baselines, including the learning-rate check.

\subsection{Models, training, and operator-product accounting}\label{app:training}

Both primary networks receive two $62\times62$ fields: residual divided by its
root-mean-square magnitude and the centered log coefficient. A 28-channel
full-resolution stream, one half-resolution stream, skip connections, and a
one-channel decoder produce a dense direction. Each graph has 99,737
parameters. The output scale is immaterial because the exact line search sets
its deployed magnitude. The Darcy operator uses harmonic face fluxes and has
$62^2$ interior unknowns; this discretization yields an SPD linear system. Both
losses train from scratch on the same matched recurrent-state training set and
select checkpoints by their own held-out objectives.

\begin{table}[h]
\centering
\caption{The primary recurrent comparison changes only the complete training
loss. A
checkmark marks a shared component; each loss selects its own checkpoint using
held-out validation states.}
\label{tab:matched_design}
\small
\begin{tabular}{lll}
\toprule
Component & Residual-DCDM & \method{} \\
\midrule
CNN / trainable parameters & dense / 99,737 & same \checkmark \\
Training states & shared depths 0--6 & same \checkmark \\
Darcy seeds; screened seeds & 811--813; 821--823 & paired \checkmark \\
Optimizer / learning rate & Adam / $10^{-4}$ & same \checkmark \\
Batch / epochs / clipping & 32 / 1,000 / 1 & same \checkmark \\
Cached-span projection & yes & same \checkmark \\
Held-out selection & residual loss & energy loss \\
Online recurrence / operator products & seven full-memory / eight & same \checkmark \\
Solution labels & none & none \checkmark \\
\bottomrule
\end{tabular}
\end{table}

\begin{table}[h]
\centering
\caption{Matched recurrent-state training lowers both field-error endpoints
while preserving the advantage of the complete \method{} loss. Exact
relative field errors after eight operator products correspond to Figure~\ref{fig:core_evidence}a;
validation selects seed 812 for both Darcy arms and residual seed 822 and energy
seed 823 on screened Poisson.}
\label{tab:core_endpoints}
\small
\begin{tabular}{llrr}
\toprule
Problem & Training states & Residual-DCDM & \method{} \\
\midrule
Darcy & initial state & $6.251e{-5}$ & $5.210e{-6}$ \\
Darcy & matched recurrent state & $6.432e{-6}$ & $6.569e{-7}$ \\
Screened Poisson & initial state & $1.008e{-5}$ & $6.297e{-8}$ \\
Screened Poisson & matched recurrent state & $6.431e{-9}$ & $6.875e{-10}$ \\
\bottomrule
\end{tabular}
\end{table}

Residual-DCDM and \method{} are trained with Adam at $10^{-4}$, batch size 32,
gradient clipping at one, and 1,000 deterministic epochs. They start from
paired initial weights for seeds 811--813 on Darcy and 821--823 on screened
Poisson. Under recurrent training, validation selects seed 812 for both Darcy
objectives, residual seed 822 and energy seed 823 on screened Poisson.
Checkpoint selection minimizes each model's own balanced objective. Darcy has
160 training and 40 validation coefficient fields. The shared fixed training set
samples residual- and energy-source trajectories at depths 0--6, giving 2,560
training and 640 validation states; screened Poisson has 576 and 192. The
initial-state arm uses the earlier 1,280/320 Darcy training set. No test instance enters
either training or selection set.

Every recurrent training state stores the preceding directions and operator images.
Backpropagation traverses the cached-span projection and one fresh application
of $A$ to $p_\psi$, but never a numerical solution. The fixed training set is shared
byte-for-byte across objectives and is not regenerated from the model being
trained. Both methods then use the same full-memory recurrence at deployment.

The archived training receipts record 35.0 to 35.5 minutes per Darcy energy run and
8.1 to 8.9 minutes per screened-Poisson energy run; matched residual runs take
37.2 to 39.9 and 8.0 to 8.6 minutes, respectively. These are observed run times,
not cross-hardware benchmarks. Each 1,000-epoch run evaluates one differentiable
operator product per training state and epoch, or 2.56 million Darcy and 0.576
million screened-Poisson operator products, plus validation. A tensor-only CNN checkpoint occupies
about 0.39 MiB in the curated release. The cached shared training sets occupy
308 and 74 MiB compressed.
Creating each training set advances two fixed source trajectories for six corrections,
which costs 12 operator products per initial state: 19,200 for Darcy and 4,608 for
screened Poisson.

\begin{table}[h]
\centering
\caption{Three ways to normalize the energy decrease; only the first two are
solution-free. Sensitivity refers to the 2D normalizer study in
Section~\ref{sec:controls}.}
\label{tab:normalizers}
\small
\begin{tabular}{llll}
\toprule
Normalizer & Definition & Extra offline cost & Used for \\
\midrule
Coarse $Z_N$ & $g^\top G^{-1}g$ ($N$ vectors) & $N$ images $Av_j$ per operator & 2D primary ($N=32$); sensitivity \\
Generic $Z_{\rm SD}$ & $(r^\top r)^2/(r^\top Ar)$ & at most one $Ar$ per state & 3D studies; 2D sensitivity \\
Exact & $e^\top Ae=r^\top A^{-1}r$ & requires the solution & supervised references \\
\bottomrule
\end{tabular}
\end{table}

The operator-product count includes the initial residual $r_0=b-Ax_0$. Each DCDM
direction consumes one additional application of $A$. Full-memory
orthogonalization reuses cached $Ap_j$ and therefore changes
storage and vector arithmetic, but not this logical operator-product count. The exact
black-box 32-mode reference needs $1+6+32=39$ operator products: $r_0$, six DCDM
directions, and the 32 images $Av_j$; its final update reuses those images.
In method names, a suffix $k$ denotes $k$ learned corrections, and
\textsc{FM} denotes full-memory orthogonalization.

\paragraph{Operator access and cost accounting.}
Network inference, vector operations, and inner products are timed but not
counted as operator products. Offline products (Table~\ref{tab:normalizers})
are reported rather than hidden in the deployment budget; the $N$ images $Av_j$
behind $Z_N$ are reused across an operator's training states, and our
structured-grid code forms the same Gram matrix from the stencil. Counting
operator products models callable operators whose coefficients are visible to a
learned component but whose assembly is unavailable online. Because the network
reads the coefficient field, which on our structured grids determines the
stencil, this setting does not exclude rediscretized multigrid or assembled
deflation; operator products are therefore a budget for the opaque-operator
setting only, not a measure of arithmetic cost. Appendix~\ref{app:robustness}
measures direct coarse assembly, AMG, and the arithmetic cost of the network.

\paragraph{Cached-span projection.}
At step $t$, let $P=[p_0,\ldots,p_{t-1}]$ and $Q=AP$. The new raw direction's
cached-span component is removed by
\begin{equation}
c=(P^\top Q)^{-1}Q^\top d,\qquad p=d-Pc. \label{eq:projection}
\end{equation}
This is classical full-memory conjugate-direction orthogonalization, identical
for the two learned losses; it uses cached products and no new call to $A$.
Because the cached directions are $A$-conjugate, $P^\top AP$ is diagonal, so
the evaluator applies Equation~\ref{eq:projection} sequentially,
$p\leftarrow p-p_j\,(p^\top Ap_j)/(p_j^\top Ap_j)$ for each cached $j$, reusing
the cached $Ap_j$ rather than solving a potentially ill-conditioned Gram system.
When $P^\top r=0$, projection preserves $p^\top r=d^\top r$ and reduces the
denominator to $p^\top Ap=d^\top Ad-c^\top(P^\top AP)c$. Hence it cannot
reduce $\Delta_A$. Any exact line step with $p^\top Ap>0$ already cannot increase
energy error; the projection's content is that the step is optimal over
$\operatorname{span}(P,d)$ rather than over $d$ alone. The
guarantee concerns energy, not field error: eigenvalue bounds give
$\lambda_{\min}\|e\|_2^2\leq\|e\|_A^2\leq\lambda_{\max}\|e\|_2^2$, so energy
monotonicity controls $L^2$ only up to the condition number and does not imply
per-step $L^2$ monotonicity. This is why the headline $L^2$ claim is empirical
and paired, while this projection fact only explains the shared recurrence.

For $w=VG^{-1}g$, Galerkin orthogonality gives $V^\top A(e-w)=0$ and therefore
\[
r^\top A^{-1}r=\|e\|_A^2=\|w\|_A^2+\|e-w\|_A^2,
\qquad \|w\|_A^2=Z.
\]
Thus $Z\leq r^\top A^{-1}r$, with strict positivity when $g\ne0$. The matched
recurrent trainer evaluates the loss using $\max(Z,10^{-20})$, with $Z$ computed
on the RMS-normalized residual; the training set
generator rejects $Z\leq10^{-18}$ before training. No stored state activates
either threshold. Because $\Delta_A$ can exceed $Z$, the resulting loss
is not restricted to $[0,1]$.

The 32-mode normalizer $Z$ in Equation~\ref{eq:energy_loss} is recomputed for
each training state from a Gram matrix formed once per operator. Being constant
in the network, it leaves each state's optimum unchanged but alters cross-state
weighting for a finite-capacity shared network.

Primary recurrence arithmetic, operator products, line searches, and reported
metrics use float64; CNN inference uses float32 before casting its direction to
float64. The evaluator rejects nonfinite directions and nonpositive curvature
$p^\top Ap\leq10^{-24}$. Reference targets are
accepted only after a true relative residual below $10^{-11}$ (and below
$10^{-12}$ for the supervised-label construction).

\subsection{Estimand and uncertainty}\label{app:estimand}

A warm-start model is identified by its architecture, independent training-data
root, and ensemble member. The Darcy population has ten FNO models (five
members for each of roots B and C) and six U-Net models (three members for each root).
A \emph{warm-start cell} is one combination of architecture and data root. For each coefficient field,
we first average members within its warm-start cell and then average the four
warm-start cell means
with equal weight. Thus the primary sample size for field uncertainty is
1,000, not 16,000. A shared bootstrap draw resamples these coefficient
instances and applies the same indices to every method and warm-start model. Reported
paired intervals are the 2.5 and 97.5 percentiles over 20,000 draws. They do
not include checkpoint-retraining uncertainty.

\paragraph{Primary paired estimates.}
Relative to initial-state training, the matched recurrent-state
Residual-DCDM field endpoint is $9.7\times$ lower on Darcy and more than three
orders of magnitude lower on screened Poisson; the \method{} endpoint also
improves. After eight operator products, all 1,000 Darcy instances, 16 warm-start model
means, four balanced warm-start cells, 96 screened coefficient identities (each
evaluated in all four strata), and four
screened strata favor \method{}. The paired field-difference intervals are
$[5.649,5.903]\times10^{-6}$ on Darcy and
$[4.994,6.561]\times10^{-9}$ on screened Poisson. Exact endpoints appear in
Table~\ref{tab:core_endpoints}.

\paragraph{Protocol chronology.}
Darcy development fields come from \texttt{darcy\_train\_64.pt} (Zenodo 12784353)
and evaluation fields from \texttt{piececonst\_r421\_N1024\_smooth2.mat} (Zenodo
12529654; Section~\ref{sec:experiments}). The $128^2$ and $256^2$ transfers
instead use fields 0--255 and 256--511 of \texttt{darcy\_test\_64.pt} (Zenodo
12784353), upsampled by nearest neighbor; neither set overlaps the training
split. The warm-start models were trained on separate, non-overlapping index
ranges of \texttt{darcy\_train\_64.pt}. The Darcy and screened-Poisson evaluation populations had
been scored by earlier residual-trained and exploratory methods before the
energy objective was introduced, and an earlier 500-epoch version of the method
was scored on them before the reported recipe; the main method and the
matched-state comparison are therefore post hoc. Checkpoints are always selected
on validation data. The 32 sine modes and the eight-product budget were
inherited from earlier development work, and the learning rate $10^{-4}$ and
1,000 epochs follow the released DCDM defaults.

The resolution-transfer, native-$128^2$ matched recurrent-state, FNO,
shared-operator $64^3$ pressure, and ModelNet10-derived 3D studies each fixed their
data, selection rule, metrics, and analysis before the corresponding outputs
were scored. Historical records retain dated specifications, code hashes and implementation
corrections; the supplement includes protocols and result records for the rebuttal
additions. These document the reported sequence of decisions but are not
third-party preregistrations or independent proof of timing.

The following were added after the primary study: the objective-by-weighting
factorial (screened Poisson assembles cells whose training and evaluation were
fixed beforehand; the Darcy arms are a later replication on fixed selected
checkpoints), the normalizer-size, generic-scale, and local-hat sensitivity
studies, and the summary that every tested 2D coarse normalizer stays at most 0.22
times the same-seed Residual-DCDM field error. That summary is a check on
already reported results, and its threshold was chosen after a rough estimate
was known. The 3D coarse-normalizer follow-up (Appendix~\ref{app:modelnet3d})
was specified after the $Z_{\rm SD}$ 3D results were known but before its
normalizer was built or any arm trained; its protocol fixed the basis, arms,
endpoint, interpretation branches, and the rule that it would enter this paper
only if favorable. Its outputs are included in the supplement regardless. The optimizer and
exact-normalizer controls, and their extension to a nine-configuration grid with
the tuned exact normalizer and the step-overshoot control
(Appendices~\ref{app:mechanism} and~\ref{app:robustness}), each followed a
protocol that fixed arms, selection rules, interpretation branches, sealed
predictions, and hashed inputs before training; they are post hoc on the opened
evaluation sets, and every predeclared outcome is reported, including the sealed
predictions that failed.

\subsection{3D details: ModelNet10 and shared-operator pressure}\label{app:modelnet3d}

\begin{figure}[t]
\centering
\includegraphics[width=0.9\linewidth]{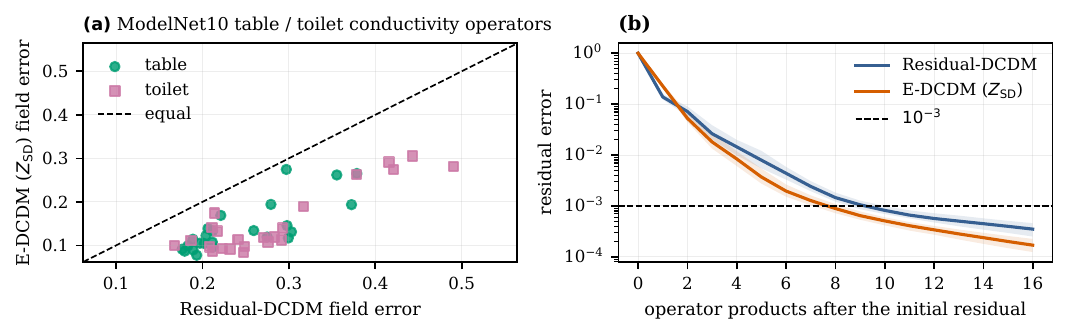}
\vspace{-4mm}
\caption{\method{}~($Z_{\rm SD}$) improves every one of the 47 held-out 3D operators and reaches relative residual $10^{-3}$ earlier. ``Table'' and ``toilet'' are held-out ModelNet10 object categories; each mesh defines a 3D conductivity operator. (a) Each
point averages five paired seeds and 20 shared states; all lie below equality.
(b) Median rollout with interquartile bands over 470 runs across seeds and problems.}
\label{fig:modelnet3d}
\vspace{-3mm}
\end{figure}

The official ModelNet10 archive has SHA-256
\texttt{9d8679435fc07d1d\allowbreak 26f13009878db164\allowbreak
a7aa8ea5e7ea3c88\allowbreak 80e42794b7307d51}.
Lexicographic selection gives 72 training, 16 validation, and 48 test meshes;
two test meshes voxelize identically, so claims use 47 unique operators (24
table and 23 toilet). Each operator contributes two right-hand sides, two state
sources, and depths 0--4. Within an operator, these 20 states are averaged;
operators are averaged within category and the two categories receive equal
weight. The bootstrap resamples unique operators within category. No seed is
selected: each operator first averages all five separately validation-selected
models. The protocol was frozen before state preparation; a pre-test amendment
clarified seed averaging, category balance, duplicate handling, and the exact
bootstrap estimand before any test label was opened.
This study normalizes energy decrease by
$Z_{\rm SD}=(r^\top r)^2/(r^\top Ar)$ rather than importing the 2D sine
basis. The shared-operator $64^3$ extension makes the same choice; a coarse
alternative is tested below. Consequently,
the 3D results support the complete energy-decrease objective under this
generic solution-free scale, not energy geometry in isolation; the stronger
primary 2D endpoint additionally depends on its tested coarse state weighting.

\begin{table}[h]
\centering
\caption{Every paired seed favors \method{}~($Z_{\rm SD}$) on independent 3D operators.
Field entries are category-balanced one-step errors.}
\label{tab:modelnet3dseeds}
\small
\begin{tabular}{lrrr}
\toprule
Seed & Residual-DCDM & \method{}~($Z_{\rm SD}$) & Reduction \\
\midrule
1201 & $.2417$ & $.1787$ & $26.1\%$ \\
1202 & $.2456$ & $.1381$ & $43.8\%$ \\
1203 & $.2696$ & $.1436$ & $46.7\%$ \\
1204 & $.3153$ & $.1350$ & $57.2\%$ \\
1205 & $.2471$ & $.1389$ & $43.8\%$ \\
\bottomrule
\end{tabular}
\end{table}

Averaging the five seeds gives category-balanced field error $0.264$ for
Residual-DCDM and $0.147$ for \method{}~($Z_{\rm SD}$). The reductions are 42.8\% for table
and 45.7\% for toilet. Within 16 operator products after the initial residual, \method{}~($Z_{\rm SD}$) reaches
relative residual $10^{-3}$ on all 470 runs across seeds and problems, with median eight
products, versus 465/470 and median ten for Residual-DCDM. These product counts
exclude inference and history-management cost.

\paragraph{Coarse normalizer on the 3D operators (follow-up).}
To test whether coarse state weighting also helps in 3D, we replaced
$Z_{\rm SD}$ by a Galerkin normalizer $Z^{\rm hat}_{64}=g^\top G^{-1}g$,
$G=V^\top AV$, where $V$ is the $4\times4\times4$ tensor product of the
one-dimensional Dirichlet piecewise-linear hats of the 2D basis-family control
(Appendix~\ref{app:normalizer_sensitivity}), each unit-normalized (rank 64).
Hats rather than sines were fixed in advance because the manufactured 3D
solutions are sums of sine modes of frequency 1--4, which a sine coarse space
would nearly contain. Everything else is unchanged: states, network, optimizer,
epoch cap, batch order, and per-seed initial weights; the Residual-DCDM and
$Z_{\rm SD}$ checkpoints are reused. A 20-epoch replay of the $Z_{\rm SD}$ run
through the new trainer reproduced its validation curve exactly, as did
re-evaluation of the reused arms. The primary arm uses raw $Z^{\rm hat}_{64}$; a
secondary arm rescales it to the training mean of $1/Z_{\rm SD}$. On depth-0
training states, $Z^{\rm hat}_{64}$ captures a median 30\% (maximum 59\%) of the
exact error energy.

\begin{table}[h]
\centering
\caption{A local-hat coarse normalizer modestly improves on $Z_{\rm SD}$ in 3D.
Category-balanced one-step field error; ratios are relative to same-seed
$Z_{\rm SD}$ (below one favors hats). Residual-DCDM: $.2639$.}
\label{tab:modelnet3dhat}
\small
\begin{tabular}{lrrrrr}
\toprule
Seed & $Z_{\rm SD}$ & Hat raw & Ratio & Hat mean-matched & Ratio \\
\midrule
1201 & $.1787$ & $.1520$ & $.851$ & $.1317$ & $.737$ \\
1202 & $.1381$ & $.1363$ & $.987$ & $.1361$ & $.986$ \\
1203 & $.1436$ & $.1359$ & $.947$ & $.1496$ & $1.042$ \\
1204 & $.1350$ & $.1295$ & $.959$ & $.1352$ & $1.002$ \\
1205 & $.1389$ & $.1294$ & $.932$ & $.1325$ & $.954$ \\
\midrule
Pooled & $.1469$ & $.1366$ & $.930$ & $.1370$ & $.933$ \\
95\% interval & & & $[.908,.951]$ & & $[.909,.954]$ \\
\bottomrule
\end{tabular}
\end{table}

Raw $Z^{\rm hat}_{64}$ lowers all three one-step errors relative to
$Z_{\rm SD}$ (field $0.930$, energy $0.959$, residual $0.956$), in both
categories (table $0.909$, toilet $0.950$), on 41 of 47 operators and all five
seeds. Against Residual-DCDM it lowers field error by 48.2\%
($[44.4,52.2]\%$; 44.3\% for $Z_{\rm SD}$) with every operator improving, and it
meets all five predeclared usefulness criteria, but its one-step residual error
remains $1.32$ times higher ($1.38$ for $Z_{\rm SD}$). The gain is modest and
one-step: rollouts reach relative residual $10^{-2}$ and $10^{-3}$ on all 470
runs with the same medians as $Z_{\rm SD}$ (4 and 8 products), and median field
error is 7\% lower after seven corrections but 2\% higher after 16. The
mean-matched arm has a similar pooled ratio but favors hats on only three
seeds and 38 operators, and 99.6--100\% of training batches clip in every arm
audited, so, as in 2D, this does not isolate basis geometry from optimization
under the fixed clipping rule. The follow-up therefore shows that a
preselected coarse Galerkin normalizer is compatible with the 3D result and
improves it modestly; it does not show that sine $Z_{32}$ transfers, or that
coarse weighting is needed in 3D, where $Z_{\rm SD}$ already provides most of
the gain.

\paragraph{Multi-step 3D follow-up.}
Post hoc reaggregation of the existing zero-start rollout traces gives the
field-error ratios in Table~\ref{tab:modelnet_rollout}. These differ from the
fixed-state one-step endpoints above. Coarse-free energy training wins on 46 of
47 operators at one correction and all 47 thereafter; mean-matched hats win on
all 47 at every listed budget. The energy objective helps with both normalizers,
but the additional coarse-weighting effect is much smaller than in 2D.

\begin{table}[ht]
\centering
\caption{Post hoc 3D rollout field-error ratios to Residual-DCDM, 47 held-out
ModelNet10 conductivity operators and five seeds. Budgets count corrections
after the initial residual; mean-matched hats rescale the training mean inverse
weight to the default normalizer.}
\label{tab:modelnet_rollout}
\small
\begin{tabular}{lrrrrr}
\toprule
Normalizer & 1 & 4 & 7 & 10 & 16 \\
\midrule
Coarse-free & 0.65 & 0.21 & 0.24 & 0.28 & 0.35 \\
64 hats, raw & 0.61 & 0.17 & 0.22 & 0.30 & 0.34 \\
64 hats, mean-matched & 0.61 & 0.19 & 0.21 & 0.26 & 0.28 \\
\bottomrule
\end{tabular}
\end{table}

\paragraph{Shared-operator $64^3$ pressure paired-seed audit.}
The shared-operator $64^3$ pressure study changes application and scale but shares fixed
matrices within its two simulations. The validation-selected \method{}~($Z_{\rm SD}$) model
lowers field error by 59.4\% on all six held-out right-hand-side frames (84
states: 14 source-by-depth roles per frame) and
reaches relative residual $10^{-3}$ in 9--10 operator products after the initial residual; matched
Residual-DCDM reaches none within 16. We therefore treat this result as
descriptive support rather than six independent replicates (a reading adopted
after scoring).

\begin{table}[H]
\centering
\caption{Every shared-operator $64^3$ pressure seed improves field and energy error.
Entries are Residual-DCDM / \method{}~($Z_{\rm SD}$) means across all 84 held-out states;
validation, not these errors, selects seed 852 for both arms.}
\label{tab:3dseeds}
\small
\begin{tabular}{lrrr}
\toprule
Seed & Field error & Energy error & Residual error \\
\midrule
851 & $.673/.277$ & $.318/.142$ & $.0950/.145$ \\
852 & $.732/.298$ & $.326/.143$ & $.0953/.139$ \\
853 & $.551/.343$ & $.301/.157$ & $.0923/.147$ \\
\bottomrule
\end{tabular}
\end{table}

All paired seeds improve field and energy error but worsen the immediate
residual, consistent with the objective weighting. Full 16-step trajectories
for every seed and all four baselines were recorded in the original study.

\subsection{Paired-seed and native-grid trajectory audits}\label{app:paired_audits}

\begin{table}[h]
\centering
\caption{Every paired seed favors energy training on field error.
Entries are reductions of the balanced mean error from residual- to
energy-objective training after eight operator products; field error improves for every instance, warm-start
model, and stratum.}
\label{tab:seeds}
\small
\begin{tabular}{lrrrr}
\toprule
Problem & Paired seed & Field & Energy & Residual \\
\midrule
Darcy & 811 & $88.0\%$ & $83.5\%$ & $65.0\%$ \\
      & 812 & $89.8\%$ & $85.4\%$ & $69.8\%$ \\
      & 813 & $89.6\%$ & $85.6\%$ & $67.9\%$ \\
Screened & 821 & $84.8\%$ & $79.7\%$ & $56.9\%$ \\
         & 822 & $85.1\%$ & $80.0\%$ & $57.2\%$ \\
         & 823 & $88.8\%$ & $84.5\%$ & $66.5\%$ \\
\bottomrule
\end{tabular}
\end{table}

This audit pairs networks initialized from the same weights and evaluates all
six pairs; no seed is selected from test outcomes. It is a finite sensitivity
check, not a confidence interval over optimization randomness.

\paragraph{FNO direction network.}
The architecture control replaces the CNN by the official NeuralOperator FNO (four
layers, width 16, 12 modes per direction; 89,553 parameters versus 99,737) behind
the same input channels, losses, line step, projection, and recurrence. It trains
on the same matched recurrent Darcy states (2,560 training and 640 validation rows)
with paired seeds 841--843, Adam at $10^{-4}$, clipping at one, and 1,000 epochs,
and each loss selects its own checkpoint by validation. On the 1,000 evaluation
fields crossed with all 16 warm-start models, \method{} lowers eight-product field
error from $9.38\times10^{-2}$ to $1.28\times10^{-3}$ ($98.6\%$), energy error by
$95.8\%$, and residual error by $89.0\%$; every instance, warm-start model, and cell
favors it. Both FNO arms stay far above the CNN errors, and the residual-trained FNO
is nearly flat after its first correction. The analysis was fixed before any FNO
checkpoint was trained or evaluated, but the control is post hoc to the primary
study.

\begin{figure}[H]
\centering
\includegraphics[width=0.94\textwidth]{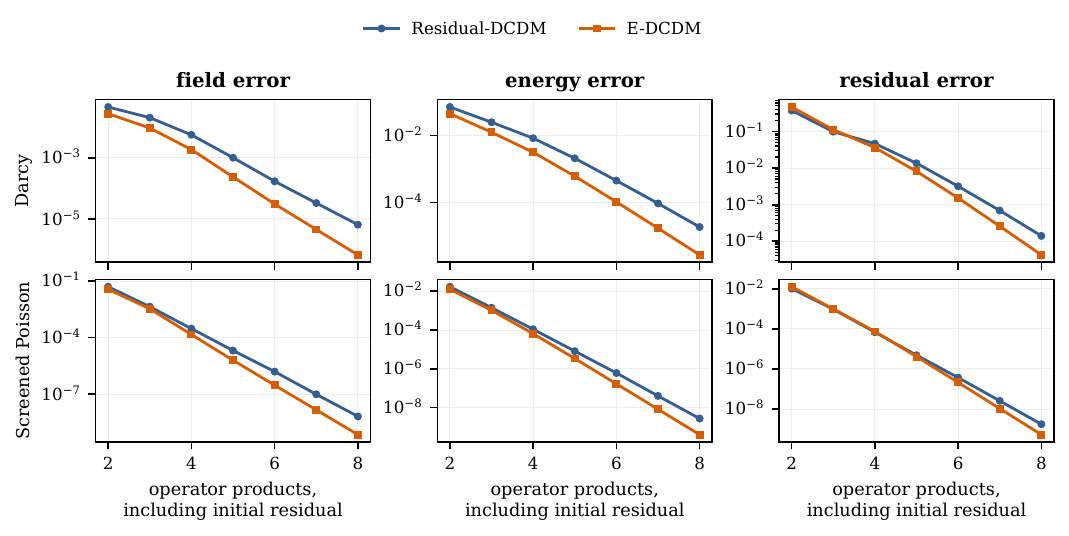}
\caption{All three errors fall at every operator product under matched
recurrent-state training. \method{} is lower in field and energy error
throughout and in residual error from product four (Darcy) or five (screened
Poisson) onward. Curves use validation-selected checkpoints.}
\label{fig:objective_trajectories}
\end{figure}

After eight operator products, \method{} lowers Darcy energy and residual errors by 85.4\%
and 69.8\%, and screened-Poisson energy and residual errors by 85.2\% and
69.8\%, respectively.

\FloatBarrier
\subsection{Mechanism controls}\label{app:mechanism}

\paragraph{Expanded verified numerical eigenmode audit.}
The main spectral result uses all 640 states in the matched recurrent-state Darcy validation
set, spanning 40 coefficient fields and 28
strata defined by architecture, source, and depth. We cache 16 eigenvectors at either end of
each operator's spectrum, balance the strata, and bootstrap coefficient
instances so repeated states from one operator remain clustered. The maximum
relative eigenpair residual is $9.99\times10^{-11}$. Under the same additional
inverse-$Z$ weighting and initialization seed matched in three pairs,
energy geometry removes 4.02 percentage points more low-mode field power, with
95\% interval $[3.52,4.54]$, and wins all 28 strata for every seed. Residual
geometry removes 14.84 points more high-mode residual power, with interval
$[10.46,19.46]$; after seed averaging it wins 25 strata and wins 22, 24, and 25
strata for the individual seeds. Comparing the two complete primary losses
gives the same direction, with differences 5.56 and 18.80 points and 28/28 and
24/28 stratum agreement, respectively. The
640-state results replace, rather than pool with, the smaller
one-state-per-stratum diagnostic.

\begin{figure}[h]
\centering
\includegraphics[width=\linewidth]{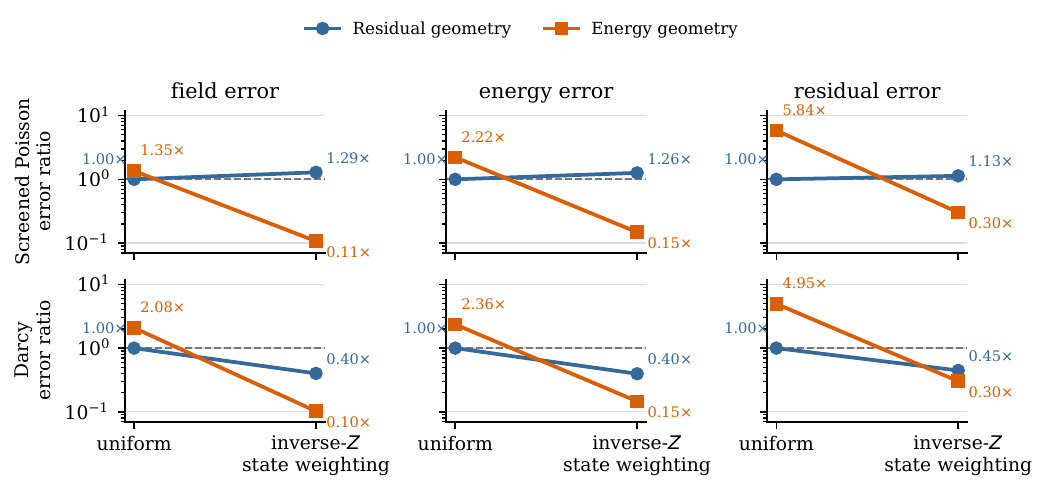}
\caption{The complete \method{} loss is best on all three errors of both PDEs
after eight operator products. Values are relative to Residual-DCDM for the
validation-selected network of each cell. Uniform-energy training underperforms
Residual-DCDM on both PDEs, while inverse-$Z$ weighting of the residual loss
helps on Darcy but not on screened Poisson. Exact values are in
Tables~\ref{tab:factorial} and~\ref{tab:factorial_darcy}.}
\label{fig:factorial}
\end{figure}

\begin{figure*}[h]
\centering
\includegraphics[width=0.9\textwidth]{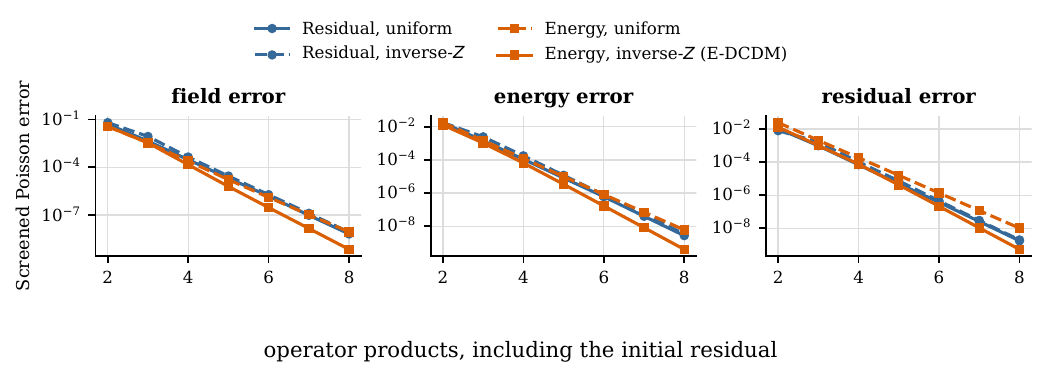}
\caption{The complete \method{} loss separates from the other configurations
after the first steps. All four screened-Poisson factorial configurations use
the same matched recurrent-state training set; energy geometry with uniform
state weights lowers early field error but loses that advantage by seven
operator products, and the complete loss is lowest on all three metrics after
eight.}
\label{fig:factorial_trajectories}
\end{figure*}

\paragraph{Objective-by-weighting factorial.}
All 2D training losses evaluate $\Delta_A$ and $Z$ on the RMS-normalized residual
$\tilde r=r/\mathrm{rms}(r)$; this leaves Equation~\ref{eq:energy_loss} unchanged
because $\Delta_A/Z$ is scale invariant, but it matters for the other cells. Let
$\bar Z$ be the training-split mean of $Z(\tilde r)$. The four objectives are
\begin{equation}
\mathcal L_{R,U}=\mathcal L_R,\quad
\mathcal L_{R,Z^{-1}}=\frac{\bar Z}{Z}\mathcal L_R,\quad
\mathcal L_{E,U}=1-\frac{\Delta_A(\tilde r)}{\bar Z},\quad
\mathcal L_{E,Z^{-1}}=1-\frac{\Delta_A}{Z}, \label{eq:factorial_losses}
\end{equation}
and the last is \method{}. For any error metric $Q$, the multiplicative
interaction is $I_Q=(Q_{E,Z^{-1}}/Q_{R,Z^{-1}})/(Q_{E,U}/Q_{R,U})$; values below
one indicate a combination-specific gain beyond the two main effects.
For the screened-Poisson row of Figure~\ref{fig:factorial} we retrain all three seeds in
the two new configurations, $\mathcal L_{R,Z^{-1}}$ and $\mathcal L_{E,U}$, on
the exact shared matched recurrent-state training set. The constant $\bar Z$
only matches numerical scale; the weighting comes from $1/Z$, and $\bar Z$
changes neither relative state weights within a configuration nor the minimizer
of its aggregate loss. Because $\Delta_A(\tilde r)=\Delta_A(r)/\mathrm{rms}(r)^2$,
the uniform-energy cell weights states by $1/\|r\|_2^2$ (relative to the exact
relative-energy loss, by $\|e\|_A^2/\|r\|_2^2$), and the inverse-$Z$ cells use
$Z(\tilde r)=Z(r)/\mathrm{rms}(r)^2$. The factorial does not test a raw residual magnitude:
Residual-DCDM keeps its per-state $\|r\|_2^2$ denominator, so inverse-$Z$
weighting is crossed only with this normalized residual loss. Validation selects seed 823 for uniform-energy training and seed
822 for inverse-$Z$-weighted residual training. On screened Poisson after eight operator products, neither isolated
change improves any reported error; only their combination does. Thus the
normalizer is not cosmetic, and its benefit there comes from its interaction
with energy geometry rather than from a generally superior sampling weight. The
field interaction computed within each seed is 0.070, 0.072, and 0.064 for seeds
821--823. The validation-selected cells come from different seeds; their
interaction factors for field, energy, and residual are 0.061, 0.053, and 0.046,
with instance-clustered 95\% intervals $[0.053,0.070]$, $[0.046,0.060]$, and
$[0.040,0.052]$, which condition on those networks and do not cover seed
variation.
The conclusion is not a lucky additional-configuration checkpoint: for each isolated
change, all three independently trained candidate seeds have worse field,
energy, and residual endpoints than the validation-selected residual-uniform
reference on screened Poisson. In the Darcy replication, all three
inverse-$Z$-weighted residual seeds improve all three metrics for all 16
warm-start models, while all three uniform-energy seeds worsen all three
metrics for every warm-start model. The selected combination remains best.
Uniform-energy training does lower early field error, but its advantage
disappears by seven operator products (Figure~\ref{fig:factorial_trajectories}).
Its Darcy field interaction is 0.100, 0.104, and 0.107 within seeds 811--813;
the selected cells (residual-inverse-$Z$ seed 813, uniform-energy seed 812) give
0.123 with instance-clustered 95\% interval $[0.118,0.128]$. Inverse-$Z$-weighted residual geometry improves field error
by 59.9\% for the selected checkpoint and 52.7--59.7\% across the three seeds relative to each seed's own residual model;
uniform-energy geometry worsens it by 107.8\% for the selected checkpoint and
107.8--194.7\% across seeds. The complete \method{} loss improves the selected
field endpoint by 89.8\%.

\begin{table}[h]
\centering
\caption{Only the complete \method{} loss improves every screened-Poisson
endpoint. Entries are exact eight-product values.}
\label{tab:factorial}
\small
\begin{tabular}{llrrr}
\toprule
Geometry & State weighting & $E_2$ & $E_A$ & $E_R$ \\
\midrule
Residual & uniform & $6.431e{-9}$ & $2.708e{-9}$ & $1.731e{-9}$ \\
Residual & inverse-$Z$ & $8.292e{-9}$ & $3.421e{-9}$ & $1.964e{-9}$ \\
Energy & uniform & $8.701e{-9}$ & $6.008e{-9}$ & $1.010e{-8}$ \\
Energy & inverse-$Z$ (\method{}) & $\mathbf{6.875e{-10}}$ & $\mathbf{4.010e{-10}}$ & $\mathbf{5.234e{-10}}$ \\
\bottomrule
\end{tabular}
\end{table}

\begin{table}[h]
\centering
\caption{Inverse-$Z$ weighting helps residual geometry on Darcy, but the complete
loss remains best. Entries are exact eight-product factorial values.}
\label{tab:factorial_darcy}
\small
\begin{tabular}{llrrr}
\toprule
Geometry & State weighting & $E_2$ & $E_A$ & $E_R$ \\
\midrule
Residual & uniform & $6.432e{-6}$ & $1.842e{-5}$ & $1.403e{-4}$ \\
Residual & inverse-$Z$ & $2.579e{-6}$ & $7.297e{-6}$ & $6.255e{-5}$ \\
Energy & uniform & $1.336e{-5}$ & $4.339e{-5}$ & $6.943e{-4}$ \\
Energy & inverse-$Z$ (\method{}) & $\mathbf{6.569e{-7}}$ & $\mathbf{2.693e{-6}}$ & $\mathbf{4.241e{-5}}$ \\
\bottomrule
\end{tabular}
\end{table}

\paragraph{Same-network supervised reference.}
Replacing only the energy normalizer by the exact initial error energy
$e^\top Ae=e^\top r$ gives the exact denominator unavailable to the proposed
solution-free loss and yields the solution-supervised post-step $A$-angle loss
\[
1-\frac{(p^\top Ae)^2}{(p^\top Ap)(e^\top Ae)}.
\]
Because $Ae=r$, its direction-dependent quotient
$(p^\top Ae)^2/(p^\top Ap)$ equals $\Delta_A$, so it has the same per-state
optimal direction as Equation~\ref{eq:energy_loss}, but its exact denominator
changes cross-state weighting. This control reuses the earlier initial-state
training set, with PCG labels for its 384 screened-Poisson training and
validation states (maximum residual $9.995e{-13}$); seeds, epochs, batch size,
optimizer, architecture, and validation rule match the initial-state arms. Across
the same three screened-Poisson seeds, the selected model reaches
$2.765e{-8}$ field error, versus $6.297e{-8}$ for the solution-free objective
and $1.008e{-5}$ for residual training under the same $10^{-4}$ recipe.
Under matched recurrent states the ranking reverses. A second control trains
the exact normalizer on the matched states, with float64 conjugate-gradient
labels (maximum true relative residual $1.3e{-13}$) and otherwise the $Z_{32}$
recipe. Its field error exceeds that of $Z_{32}$ on every seed: $1.81$,
$1.75$, $2.38\times$ on Darcy and $1.30$, $1.61$, $1.89\times$ on screened
Poisson (energy and residual errors agree), with selected-seed intervals
$[2.31,2.46]$ (Darcy seed 813) and $[1.22,1.39]$ (screened seed 821). It still
beats Residual-DCDM $4.0$--$5.6\times$. Because $Z_{32}$ wins, its log gain over
Residual-DCDM is $1.33$--$1.63$ (Darcy) and $1.16$--$1.41$ (screened) times that
of the exact normalizer. A sealed prediction based on the initial-state result
expected the exact normalizer to win and failed. A competing sealed prediction held on
both counts: because the exact normalizer does not down-weight smooth-error
states, it would do no better than $Z_{32}$, yet better than $Z_{\rm SD}$, which
up-weights them. Under the shared recipe, clipping confounds this comparison: the
exact arm clips fewer batches ($76$--$79\%$ Darcy, $41$--$45\%$ screened) than the
audited $Z_{32}$ seed ($96\%$, $81\%$), and removing clipping from $Z_{32}$ alone
raises its screened error $1.11$--$1.76\times$ (at $10^{-4}$;
Table~\ref{tab:optimizer_grid}). A follow-up therefore tuned the exact normalizer
over the same nine-configuration screened-Poisson grid as the other losses
(Table~\ref{tab:exact_minres_grid}). Its selection (clipping at $10^{-3}$, active
on 1.1--1.5\% of batches) remains $1.32$, $1.41$, and $1.80\times$ worse than tuned
$Z_{32}$ (interval $[1.14,1.52]$ at the validation-selected seed 821; energy
$1.26$--$1.76\times$, residual $1.23$--$1.75\times$). All 15 unclipped
configuration-matched ratios are at least $1.00$ and 11 exceed $1.25$; the
runner-up and test-selected variants give $1.32$--$2.35\times$ and
$1.89$--$1.94\times$. A sealed prediction for this follow-up expected parity or a
mixed result (geometric mean $0.9$--$1.3$) and failed ($1.49$); on Darcy, the
transferred settings give $1.48$, $1.62$, and $2.34\times$
(Table~\ref{tab:darcy_transfer}), where parity or a mixed result was also
predicted and failed. The result is consistent with the hardness-weighting
hypothesis but does not identify which states' weights matter. Residual-DCDM,
$Z_{32}$, the exact normalizer, and the step-overshoot control were tuned over the
same screened-Poisson grid; the other normalizers and Darcy were not, and neither
reference is a ceiling.

\paragraph{Step-overshoot control.}\label{app:overshoot}
For any direction $p$, the residual loss
$\mathcal L_{\rm R}(p)=\|r-\alpha(p) Ap\|_2^2/\|r\|_2^2$ of
Equation~\ref{eq:residual_loss} splits exactly as
\[
\mathcal L_{\rm R}(p)=\mathcal L_{\rm M}(p)+(\alpha(p)-\alpha_{\rm MR})^2\frac{\|Ap\|_2^2}{\|r\|_2^2},
\qquad
\mathcal L_{\rm M}(p)=1-\frac{(r^\top Ap)^2}{\|Ap\|_2^2\|r\|_2^2},
\]
with $\alpha_{\rm MR}=r^\top Ap/\|Ap\|_2^2$; both terms are invariant to rescaling
$r$, so evaluating them on $\tilde r$ changes nothing. The step-overshoot control (M)
trains $\mathcal L_{\rm M}$ on the same $A$-orthogonalized directions and matched
states, so it removes exactly the overshoot penalty. Three consequences limit its reading: it is
scored during training by a step it does not take at deployment (every model is
rolled out with the shared energy step); it is consistent only per direction, since
a residual-optimal method over the whole span would need $A^\top A$-orthogonal
history (conjugate residual or GCR) trained on its own rollouts; and deployment with
the minimal-residual step is not run, because it breaks the orthogonality of the
residual to the search space and moves the states off the training views. The
predeclared bands for the closed fraction $f$ were $f\ge0.8$ (the penalty explains
the gap), $f\le0.2$ (it does not), and $0.2<f<0.8$ (both contribute), read on all
three seeds under the shared recipe and with each loss tuned, and requiring a
one-step check before the ``does not explain'' reading. Under the shared recipe
$f=0.03$, $0.11$, $0.18$ (interval $[0.14,0.21]$ at seed 823); the one-step check
(Table~\ref{tab:one_step}) shows lower realized energy decrease than \method{} but a
deployed-step overshoot $1.24$--$1.69$ times Residual-DCDM's, so that reading is
not confirmed; at its own step the control leaves 8--22\% less residual than
Residual-DCDM leaves at the energy step, and within about 12\% of Residual-DCDM at
its own minimal-residual step. Tuned, $f=0.12$, $0.52$, $0.78$ (interval $[0.71,0.85]$ at seed 823),
spanning bands. The control selected $10^{-3}$ without clipping and beats
Residual-DCDM on 23 of the 27 configuration-seed cells, but never matches
\method{} ($M/E\ge1.44$). A sealed prediction expected both to contribute, with
$f$ of $0.3$--$0.6$ under the shared recipe and lower when tuned; the shared-recipe
values were lower and the tuned ones higher. On Darcy at the shared recipe the
control closes $0.34$, $0.45$, and $0.42$ of the gap ($M/E=3.5$--$4.0$; sealed
prediction $0.2$--$0.6$), with an
overshoot $3.4$--$3.9$ times Residual-DCDM's. Under the shared recipe the three
screened-Poisson arms also clip differently (control 25--34\%, Residual-DCDM 51\%,
\method{} 81\% of batches for the audited seeds).

\begin{table}[ht]
\centering
\caption{Screened-Poisson grid for the tuned exact normalizer (X) and the
step-overshoot control (M), seeds 821--823. Field errors are geometric means over
seeds; X/$Z_{32}$ and M/E are per-seed ratios (min--max) to \method{} ($Z_{32}$) at
the same configuration; $f$ is the closed fraction of the log field-error gap for
seeds 821/822/823;
validation is each arm's mean best validation objective; $\star$ marks each
selection. The clipping-on, $10^{-4}$ exact row reuses the earlier exact control.}
\label{tab:exact_minres_grid}
\scriptsize
\begin{tabular}{llrrrrrrr}
\toprule
Clip & Rate & X field & X/$Z_{32}$ & X valid. & M field & M/E & $f$ & M valid. \\
\midrule
on & $10^{-4}$ & $1.37e{-9}$ & $1.30$--$1.89$ & $.00320$ & $5.10e{-9}$ & $5.49$--$6.17$ & $.03/.11/.18$ & $.00349$ \\
on & $3\times10^{-4}$ & $8.66e{-10}$ & $1.54$--$1.61$ & $.00229$ & $1.76e{-9}$ & $2.11$--$4.09$ & $.13/.19/.43$ & $.00222$ \\
on & $10^{-3}$ & $1.25e{-9}$ & $1.62$--$2.35$ & $.00221^\star$ & $1.73e{-9}$ & $1.86$--$4.33$ & $.04/.48/.50$ & $.00168$ \\
on & $3\times10^{-3}$ & $1.37e{-9}$ & $0.94$--$1.55$ & $.00241$ & $3.46e{-9}$ & $2.19$--$4.98$ & $-.35/{-}.37/.28$ & $.00194$ \\
off & $10^{-4}$ & $1.67e{-9}$ & $1.04$--$1.64$ & $.00339$ & $5.43e{-9}$ & $2.94$--$7.27$ & $.29/.32/.06$ & $.00367$ \\
off & $3\times10^{-4}$ & $9.34e{-10}$ & $1.99$--$2.11$ & $.00234$ & $2.19e{-9}$ & $3.58$--$6.27$ & $.19/.03/.26$ & $.00224$ \\
off & $10^{-3}$ & $1.29e{-9}$ & $1.32$--$1.68$ & $.00227$ & $1.76e{-9}$ & $1.44$--$3.70$ & $.12/.52/.78$ & $.00162^\star$ \\
off & $3\times10^{-3}$ & $1.60e{-9}$ & $1.00$--$1.78$ & $.00245$ & $2.66e{-9}$ & $1.67$--$2.41$ & $.60/.11/.30$ & $.00191$ \\
off & $10^{-2}$ & $2.23e{-9}$ & $1.11$--$1.50$ & $.00266$ & $1.90e{-8}$ & $2.81$--$57.7$ & $-.14/.33/{-}.58$ & $.00377$ \\
\bottomrule
\end{tabular}
\end{table}

\begin{table}[ht]
\centering
\caption{One-step diagnostic on the shared-view validation states (not rollouts
of each model), seed ranges. ``Energy left'' is $1-\Delta_A/\|e\|_A^2$ after the
energy step; ``overshoot'' is the penalty $(\alpha(p)-\alpha_{\rm MR})^2\|Ap\|_2^2/\|r\|_2^2$
(Appendix~\ref{app:overshoot}); residuals are relative
squared residual norms after the energy step and after the minimal-residual step.
Shared recipe: clipping, $10^{-4}$; tuned: each arm's selection.}
\label{tab:one_step}
\scriptsize
\begin{tabular}{llrrrr}
\toprule
Setting & Model & Energy left & Overshoot & Residual (energy step) & Residual (MR step) \\
\midrule
Shared & Residual-DCDM & $.0046$--$.0050$ & $.00039$--$.00056$ & $.0039$--$.0046$ & $.0035$--$.0040$ \\
Shared & Control (M) & $.0043$--$.0051$ & $.00058$--$.00075$ & $.0039$--$.0044$ & $.0033$--$.0036$ \\
Shared & \method{} & $.0034$--$.0037$ & $.00081$--$.00085$ & $.0065$--$.0068$ & $.0056$--$.0060$ \\
Tuned & Residual-DCDM & $.0030$--$.0035$ & $.00023$--$.00026$ & $.0019$--$.0020$ & $.0017$--$.0018$ \\
Tuned & Control (M) & $.0031$--$.0032$ & $.00030$--$.00035$ & $.0019$--$.0020$ & $.0016$--$.0017$ \\
Tuned & \method{} & $.0023$ & $.00030$--$.00045$ & $.0033$--$.0037$ & $.0029$--$.0032$ \\
Tuned & Exact normalizer & $.0022$--$.0023$ & $.00029$--$.00037$ & $.0030$--$.0032$ & $.0027$--$.0028$ \\
\bottomrule
\end{tabular}
\end{table}

\begin{table}[ht]
\centering
\caption{Darcy with the screened-Poisson selections transferred (not tuned on
Darcy), seeds 811--813. Ratios are same-seed eight-product field errors;
shared-recipe values in parentheses. The step-overshoot control uses the shared
recipe.}
\label{tab:darcy_transfer}
\scriptsize
\begin{tabular}{lrrr}
\toprule
Quantity & 811 & 812 & 813 \\
\midrule
\method{}/Residual-DCDM & $.129$ ($.120$) & $.118$ ($.102$) & $.112$ ($.104$) \\
Exact/$Z_{32}$ & $1.48$ ($1.81$) & $1.62$ ($1.75$) & $2.34$ ($2.38$) \\
Exact clipped batches & 2.6\% & 2.5\% & 2.8\% \\
Control (M): $f$ & $.34$ & $.45$ & $.42$ \\
Control (M): M/E & $4.02$ & $3.49$ & $3.72$ \\
Control (M): M/Residual & $.48$ & $.36$ & $.39$ \\
\bottomrule
\end{tabular}
\end{table}

\FloatBarrier
\subsection{Normalizer sensitivity}\label{app:normalizer_sensitivity}

\paragraph{Coarse-normalizer sensitivity.}
We replace $Z_{32}$ by the energy captured in the first 8 or 64 nested sine
modes, or by
$Z_{\rm SD}=(r^\top r)^2/(r^\top Ar)$, the exact energy decrease of a
steepest-descent step. The latter is solution-free but contains no coarse
spectral model. Every alternative is trained from the paired initialization on
the same recurrent-state training set with all three seeds. The raw objective retains
its native inverse weight; the mean-matched variant rescales that weight to
match the training-split mean of $1/Z_{32}$.

\begin{figure}[t]
\centering
\includegraphics[width=\linewidth]{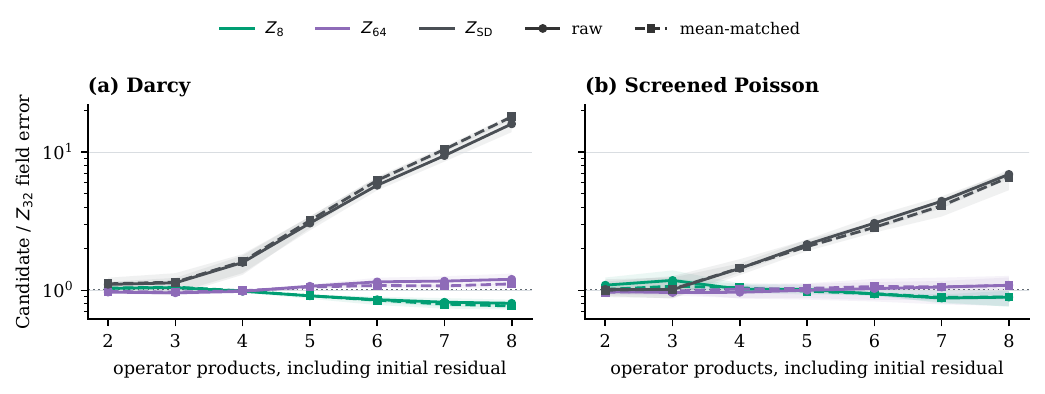}
\caption{The tested low-mode normalizers outperform $Z_{\rm SD}$, while
spectral resolution controls late recurrent accuracy. Curves show the mean candidate-to-$Z_{32}$
field-error ratio across three paired seeds; bands span those seeds. Ratios
below one favor the candidate. Raw and mean-matched objectives give the same
qualitative conclusion.}
\label{fig:normalizer_sensitivity}
\end{figure}

\begin{table}[t]
\centering
\caption{No tested denominator is practically equivalent to $Z_{32}$.
Entries are eight-product field-error ratios to the same-seed $Z_{32}$ model;
parentheses give the paired-instance 95\% interval for the checkpoint selected
using candidate validation loss (Darcy: seed 812 for $Z_8$ and $Z_{64}$, 813 for
$Z_{\rm SD}$; screened: 823 except $Z_8$ mean-matched 821 and $Z_{\rm SD}$ raw 821).
Practical equivalence, fixed before evaluation, requires all three ratios and the
interval to lie in $[0.9,1.1]$.}
\label{tab:normalizer_sensitivity}
\scriptsize
\begin{tabular}{llcc}
\toprule
Normalizer & Scale & Darcy seeds 811, 812, 813 & Screened seeds 821, 822, 823 \\
\midrule
$Z_8$ & raw & $.729,.857,.835\;([.841,.873])$ & $.996,.765,.920\;([.833,1.020])$ \\
      & mean-matched & $.753,.754,.807\;([.738,.771])$ & $.937,.763,.989\;([.837,1.059])$ \\
$Z_{64}$ & raw & $1.039,1.248,1.323\;([1.231,1.265])$ & $1.169,.860,1.240\;([1.174,1.308])$ \\
      & mean-matched & $1.112,1.110,1.121\;([1.096,1.123])$ & $1.220,.772,1.274\;([1.208,1.344])$ \\
$Z_{\rm SD}$ & raw & $16.231,17.852,13.969\;([13.456,14.493])$ & $7.201,6.410,7.127\;([6.423,8.115])$ \\
      & mean-matched & $17.125,18.319,18.698\;([18.018,19.401])$ & $5.308,7.497,6.955\;([6.494,7.461])$ \\
\bottomrule
\end{tabular}
\end{table}

Figure~\ref{fig:normalizer_sensitivity} shows that the difference emerges late
in recurrence: $Z_8$ is slightly worse after the first few Darcy operator products but overtakes
$Z_{32}$ after four or five operator products, while $Z_{64}$ crosses in the opposite
direction and $Z_{\rm SD}$ compounds sharply. A one-seed validation-only
interpolation at 16 modes improves the validation mean of the directional term
$\Delta_A/Z$ over $Z_{32}$ by 29.7\% on
Darcy and 31.1\% on screened Poisson before mean matching, but is 3.0\% and
6.4\% worse after mean matching. Held-out test roles were not opened for this
diagnostic, so it describes optimization and scale, not endpoint performance.
On Darcy, $Z_8$ improves field, energy, and residual endpoints and wins at
least 79.7\% of instances and all
16 warm-start models for every seed and scale. Screened-Poisson eight-product
field point estimates also favor $Z_8$ for every seed, but the selected
intervals overlap equality.

\begin{table}[ht]
\centering
\caption{Inverse-$Z_{32}$ weights are heterogeneous but not top-1\%-dominated;
clipping is frequent.
ESS/$n$ is effective sample size divided by state count. Gradient shares are
maxima over initial, epoch-500, and final validation checkpoints (``Top 1\%
grad.''). ``Hypoth.\ scaled'' applies the configured batch clipping
hypothetically to validation batches. Clipped-batch fractions and median
multipliers are observed during training: \method{} (E) and Residual-DCDM (R)
from the seed-811 and seed-821 training replays, which are tensor-identical to
the reported checkpoints; the exact normalizer (X) over its three seeds.}
\label{tab:normalizer_diagnostics}
\scriptsize
\begin{tabular}{lrrrrrr}
\toprule
Problem & Top 1\% weight & ESS/$n$ & Top 1\% grad. & Hypoth. scaled & Clipped (E/R/X) & Multiplier (E/R/X) \\
\midrule
Darcy & $13.5\%$ & $20.5\%$ & $19.6\%$ & $12.3\%$ & $96/82/76$--$79\%$ & $.24/.57/.40$--$.42$ \\
Screened & $12.3\%$ & $19.6\%$ & $12.5\%$ & $9.7\%$ & $81/51/41$--$45\%$ & $.28/.53/.54$--$.58$ \\
\bottomrule
\end{tabular}
\end{table}

No $Z_{32}$ value activates the $10^{-20}$ training floor or the stricter
$10^{-18}$ training-set generation rejection rule. The largest one percent of nominal
weights also remains below the predeclared 25\% concentration gate, as does
the largest one percent of realized per-example gradient norms at all three
audited checkpoints. Clipping nevertheless affects most training batches of both losses under the
shared recipe (Table~\ref{tab:normalizer_diagnostics}). The tuned
$Z_{32}$ and residual selections disable clipping; at rate $10^{-3}$ with
clipping, it affects at most $9\%$ of \method{} batches, and \method{} wins every
seed in every cell (Table~\ref{tab:optimizer_grid}). The tuned exact normalizer
selects clipping at $10^{-3}$, where it acts on 1.1--1.5\% of batches, and it is
never better than $Z_{32}$ at any unclipped matched configuration ($1.00$--$2.11\times$;
11 of 15 above $1.25$), so clipping does not explain the exact-normalizer gap.

\begin{table}[ht]
\centering
\caption{The generic $Z_{\rm SD}$ scale can lose even to Residual-DCDM.
Entries are field errors after eight operator products at each $Z_{\rm SD}$
arm's validation-selected seed (Darcy 813; screened 821 raw, 823 mean-matched), so
the Residual-DCDM and $Z_{32}$ columns are same-seed references and differ from
Table~\ref{tab:core_endpoints}; lower is better.}
\label{tab:zsd_direct}
\scriptsize
\begin{tabular}{llrrr}
\toprule
Problem & Scale & Residual-DCDM & $Z_{\rm SD}$ & $Z_{32}$ \\
\midrule
Darcy & raw & $6.407e{-6}$ & $9.348e{-6}$ & $6.692e{-7}$ \\
Darcy & mean-matched & $6.407e{-6}$ & $1.251e{-5}$ & $6.692e{-7}$ \\
Screened & raw & $6.437e{-9}$ & $7.067e{-9}$ & $9.814e{-10}$ \\
Screened & mean-matched & $6.148e{-9}$ & $4.782e{-9}$ & $6.875e{-10}$ \\
\bottomrule
\end{tabular}
\end{table}

Thus $Z_{\rm SD}$ is worse than same-seed Residual-DCDM on every Darcy seed
under both scalings; on screened Poisson the same-seed comparison is mixed
under both scalings, and $Z_{\rm SD}$ remains 5.3--7.5 times worse than same-seed
$Z_{32}$. These results establish that the tested
coarse spectral normalizer is not reproduced by the tested solution-free
energy scale. They also show that 32 modes are not insensitive and are not
optimal for the frozen field endpoint after eight operator products among the tested sizes.
Because $Z_8$ was identified in this held-out diagnostic, we do not promote it
to the primary method without a new independent test.

\paragraph{Basis-family control.}
We additionally froze one equally sized alternative before constructing its
normalizer: tensor products of four and eight piecewise-linear hats whose
centers span the first through last interior grid points. Table~\ref{tab:basis_family}
compares this local 32-vector dictionary with the same-seed global sine-32
reference. None of the four PDE-by-scale cells meets the predeclared practical-
equivalence rule. Three cells change direction across seeds; only the
mean-matched screened-Poisson cell consistently favors local hats. The largest
one percent of local inverse weights carries 11.5\% and 11.3\% of Darcy and
screened-Poisson weight, effective sample fractions are 25.7\% and 22.2\%, and
no state reaches the denominator floor. Conversely, 79.0--98.6\% of training
batches clip across the four cells and three seeds. Thus this experiment does
not isolate basis geometry from optimization under the fixed clipping rule,
and the selected-seed case intervals do not replace the visible seed spread.

\begin{table}[ht]
\centering
\caption{The local-hat normalizer is not robustly equivalent to sine-32.
Entries are eight-product field-error ratios for all paired seeds; parentheses
give the validation-selected paired-instance 95\% interval. Ratios below one
favor local hats.}
\label{tab:basis_family}
\scriptsize
\begin{tabular}{llc}
\toprule
Problem & Scale & Local-hat-32 / sine-32 \\
\midrule
Darcy & raw & $1.010,.859,.824\;([.844,.875])$ \\
Darcy & mean-matched & $.810,.880,1.050\;([1.024,1.076])$ \\
Screened & raw & $.717,1.462,.942\;([.882,1.007])$ \\
Screened & mean-matched & $.695,.664,.788\;([.739,.840])$ \\
\bottomrule
\end{tabular}
\end{table}

\FloatBarrier
\subsection{Transfer and failure boundaries}\label{app:boundaries}

\begin{figure}[t]
\centering
\includegraphics[width=0.9\linewidth]{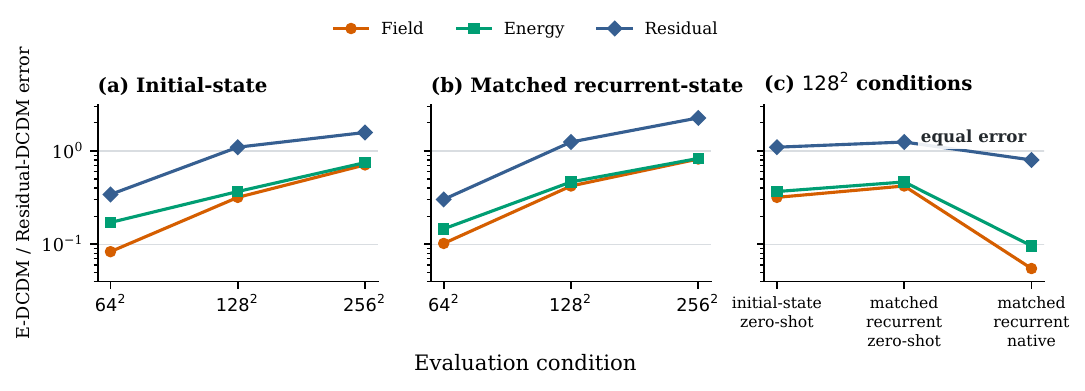}
\vspace{-3mm}
\caption{Zero-shot refinement preserves field and energy gains but reverses the
residual ranking. Eight-product error ratios, \method{}/Residual-DCDM (below one
favors \method{}). \textbf{(a, b)} The reversal occurs for initial-state and matched
recurrent-state $64^2$ checkpoints. \textbf{(c)} At $128^2$ it persists for the
matched $64^2$ checkpoint and vanishes when training at $128^2$.}
\label{fig:resolution_boundary}
\vspace{-4mm}
\end{figure}

Unless stated otherwise, these stress tests use the initial-state checkpoints; the
matched-state resolution transfer and the mixed objective schedule use matched
recurrent-state checkpoints.

\paragraph{Resolution-transfer values.}
Table~\ref{tab:resolution_values} reports the exact ratios summarized by
Figure~\ref{fig:resolution_boundary}. The transferred fields are 256 masks per
grid from \texttt{darcy\_test\_64.pt}, not the $64^2$ evaluation fields
(Appendix~\ref{app:estimand}). Every transferred condition favors
\method{} in field and energy error but reverses in residual error. All 16
warm-start model means and four balanced warm-start cell means favor field
error in every table row; the final column gives instance-level field wins.

\begin{table}[h]
\centering
\caption{Exact eight-product resolution results. Entries are \method{} error
divided by Residual-DCDM error; values below one favor \method{}. The $64^2$
point in Figure~\ref{fig:resolution_boundary}a is the native-grid initial-state
result of Table~\ref{tab:core_endpoints}.}
\label{tab:resolution_values}
\small
\begin{tabular}{llrrrr}
\toprule
Checkpoint & Evaluation & Field & Energy & Residual & Field wins \\
\midrule
Initial state & $128^2$ zero-shot & $.318$ & $.367$ & $1.096$ & $242/256$ \\
Initial state & $256^2$ zero-shot & $.708$ & $.750$ & $1.576$ & $194/256$ \\
Matched recurrent & $128^2$ zero-shot & $.421$ & $.465$ & $1.245$ & $255/256$ \\
Matched recurrent & $256^2$ zero-shot & $.819$ & $.831$ & $2.257$ & $169/256$ \\
Matched recurrent & $128^2$ native & $.055$ & $.096$ & $.800$ & $256/256$ \\
\bottomrule
\end{tabular}
\end{table}

The selected matched-recurrent transfer was post hoc, with analysis frozen
before scoring; its protocol would have withheld a failure on both grids, and both
grids passed, with results reported here. For the initial-state checkpoint at $256^2$, squared
spectral-coefficient sums are $0.00452$ versus $0.0168$ for low-frequency
field-error power and $1.55e5$ versus $4.17e4$ for high-frequency residual
power (\method{} versus Residual-DCDM). Absolute field errors increase by
orders of magnitude under transfer. In the native-$128^2$ condition, absolute
cross-condition comparisons are not monotone and both the training set and
state coverage change, so the result does not identify a retraining effect.

\paragraph{External coefficient transfer.}
We fix the validation-selected initial-state checkpoints (residual seed 811 and energy
seed 812) and evaluate 256 public CNO Darcy coefficients
\citep{Alaifari2023ConvolutionalNO}, balanced across its in- and
out-of-distribution partitions and crossed with the same 16 warm-start models.
This population had previously been used in exploratory work, but not for
training, selection, or adaptation, so this is external-covariate transfer
rather than a prospective test. After eight operator products, energy training
lowers field, energy, and residual errors by 92.25\%, 85.57\%, and 76.51\%;
field error improves for every instance.

\paragraph{Coefficient-contrast shifts.}
When Darcy contrast doubles from four to eight, the unchanged \method{}
checkpoint reaches field error $3.816\times10^{-4}$ versus
$1.354\times10^{-3}$ for Residual-DCDM, a 71.82\% reduction with paired
interval $[9.441,10.019]\times10^{-4}$. It lowers energy and residual error by
62.56\% and 36.65\%; all warm-start model and cell means improve, and field
error improves on 99.7\% of instances. This is a conditioning shift, not a
new PDE or grid.

For the exploratory extreme-contrast boundary, we reuse the 1,000 public Darcy
masks but change coefficient values from $(3,12)$ to $(3,300)$. Batched PCG
targets have maximum true relative residual $9.29e{-12}$. Neither fixed
learned recurrence is usable: field errors after eight operator products are 2.909 for
Residual-DCDM and 11.457 for \method{}, and all 16 model means favor the
residual-trained model. This negative result was generated after the
contrast-eight outcome and is not a prospective test.

\paragraph{Mixed-objective schedule.}
For a seven-correction rollout, E$m$R$n$ denotes $m$ \method{} corrections
followed by $n$ Residual-DCDM corrections, with $m+n=7$; E7 and R7 are the two
unmixed endpoints.

\begin{table}[h]
\centering
\caption{Only E6R1 satisfies the reporting rule at every tested grid.
Field gain retained is
relative to all-energy E7 versus all-residual R7; residual improvement is
relative to E7. The post hoc reporting heuristic requires both residual
improvement and at least 90\% field-gain retention.}
\label{tab:schedules}
\small
\begin{tabular}{lrrrrr}
\toprule
Grid & Schedule & Field error & Gain retained & Residual improvement & Pass \\
\midrule
$64^2$  & E6R1 & $1.194e{-6}$ & $90.7\%$ & $4.9\%$ & yes \\
        & E5R2 & $1.608e{-6}$ & $83.5\%$ & $-12.8\%$ & no \\
$128^2$ & E6R1 & $8.830e{-4}$ & $97.6\%$ & $28.2\%$ & yes \\
        & E5R2 & $9.896e{-4}$ & $88.5\%$ & $21.7\%$ & no \\
$256^2$ & E6R1 & $2.059e{-2}$ & $101.5\%$ & $32.3\%$ & yes \\
        & E5R2 & $2.107e{-2}$ & $91.1\%$ & $33.5\%$ & yes \\
\bottomrule
\end{tabular}
\end{table}

E6R1 is the only tested switch depth passing at all three grids. This
selection is descriptive and post hoc; a future study must choose a schedule
using development data before claiming adaptivity or optimality.

\FloatBarrier
\subsection{Robustness and classical baselines}\label{app:robustness}

\paragraph{Learning rate.}
On screened Poisson in the initial-state condition, with both objectives
starting from identical seed-823 weights and changing only Adam's rate,
matched rates
$\{3\mathord\times10^{-5},10^{-4},3\mathord\times10^{-4}\}$ give
field-error ratios of \method{} to Residual-DCDM of $1/30.7$, $1/160$, and
$1/218$; both objectives improve at the largest rate. Under matched
recurrent states the trend reverses: with clipping, the geometric-mean ratio
rises from $0.136$ at $10^{-4}$ to $0.217$ at $3\times10^{-4}$ and $0.242$ at
$10^{-3}$. Table~\ref{tab:optimizer_grid} gives the full screened-Poisson grid,
extended to $10^{-2}$ without clipping (had clipping been on at $10^{-2}$, it
would have acted on 0.03--0.4\% of Residual-DCDM and 1.7--1.9\% of \method{}
batches). An initial six-configuration grid, whose selections sat at its
largest rate, was extended to these nine configurations; each loss again selected
$10^{-3}$ without clipping, now an interior point. Per seed, the nine fixed
configurations give ratios $0.11$--$0.43$, and $0.03$ on one seed at $10^{-2}$, where
Residual-DCDM trains poorly. A sealed prediction that Residual-DCDM would move to
$3\times10^{-3}$ failed,
as did the predicted tuned ratio of $0.25$--$0.40$ (observed geometric mean $0.233$)
and the predicted sensitivity to selection.
For both losses the runner-up (clipping, $10^{-3}$) trails by about 1.9
across-seed standard errors, and no other configuration lies within one.
Substituting \method{}'s runner-up gives ratios $0.14$--$0.26$ and Residual-DCDM's
gives $0.26$--$0.38$; the test-selected pair (post hoc) gives $0.15$--$0.22$, and
Residual-DCDM's test-best configuration alone gives $0.25$--$0.49$. The paired interval for
the tuned ratio at the validation-selected seed 823 is $[0.168,0.206]$.
Transferring the selections to Darcy gives $0.129$, $0.118$, and $0.112$ on seeds
811--813 (shared recipe $0.120$, $0.102$, $0.104$; Table~\ref{tab:darcy_transfer}),
within the sealed prediction of $0.10$--$0.30$; Darcy was not tuned.

\begin{table}[ht]
\centering
\caption{Extended screened-Poisson optimizer grid under matched recurrent states
(seeds 821--823). Field error after eight products is the geometric mean over
seeds; ``Ratio'' is \method{}/Residual-DCDM per seed (min--max). Validation is
the mean best validation objective used for selection (lower is better; the
two losses use different objectives). The clipping-on, $10^{-4}$ row reuses the
primary checkpoints; $\star$ marks each loss's selection.}
\label{tab:optimizer_grid}
\scriptsize
\begin{tabular}{llrrrrr}
\toprule
Clip & Rate & \method{} field & Residual field & Ratio & \method{} valid. & Residual valid. \\
\midrule
on & $10^{-4}$ & $8.65e{-10}$ & $6.34e{-9}$ & $.112$--$.152$ & $-1.54346$ & $.00422$ \\
on & $3\times10^{-4}$ & $5.48e{-10}$ & $2.52e{-9}$ & $.176$--$.270$ & $-1.54560$ & $.00247$ \\
on & $10^{-3}$ & $6.66e{-10}$ & $2.75e{-9}$ & $.217$--$.293$ & $-1.54568$ & $.00204$ \\
on & $3\times10^{-3}$ & $1.07e{-9}$ & $3.00e{-9}$ & $.311$--$.434$ & $-1.54520$ & $.00240$ \\
off & $10^{-4}$ & $1.23e{-9}$ & $8.06e{-9}$ & $.122$--$.205$ & $-1.54273$ & $.00457$ \\
off & $3\times10^{-4}$ & $4.52e{-10}$ & $2.96e{-9}$ & $.133$--$.177$ & $-1.54547$ & $.00254$ \\
off & $10^{-3}$ & $8.34e{-10}$ & $3.59e{-9}$ & $.186$--$.301$ & $-1.54575^\star$ & $.00196^\star$ \\
off & $3\times10^{-3}$ & $1.26e{-9}$ & $4.04e{-9}$ & $.274$--$.370$ & $-1.54508$ & $.00228$ \\
off & $10^{-2}$ & $1.73e{-9}$ & $1.47e{-8}$ & $.029$--$.265$ & $-1.54403$ & $.00354$ \\
\bottomrule
\end{tabular}
\end{table}

\paragraph{Limited-memory recurrence.}
The released DCDM recurrence keeps only the two most recent direction/product
pairs. Re-evaluating the same fixed initial-state checkpoints with this two-memory rule
raises both methods' errors, but energy training still lowers eight-product
field error by 84.1\% on Darcy ($1.552e{-5}$ versus $9.744e{-5}$) and 99.2\%
on screened Poisson ($2.237e{-7}$ versus $2.898e{-5}$). After 12 operator products it remains
84.9\% and 99.95\% lower, respectively. Full memory strengthens the absolute
solver, but it is not the source of the objective gap.

\paragraph{Fixed spectral outputs.}
Although 95--96\% of late squared field error lies in 32 sine modes, an
energy-trained model with fixed spectral outputs is 2.4\% (Darcy) and 31.1\%
(screened Poisson) worse than full-memory Residual-DCDM after seven
corrections. All arms of this control train on the same full-memory states
after six Residual-DCDM corrections (three seeds, 500 epochs, batch size 64)
with the same placement and line update; the reported spectral model, like the
dense model, is trained through the same cached-span projection. It has
99,493 active parameters, 0.25\% below the dense 99,737 (its 23,941 unused
routing parameters receive no gradient; an earlier width-48 version had
44,473); output parameterization and preprocessing necessarily still differ,
so matching capacity and projection does not isolate every architectural
choice. Every energy-trained dense seed instead improves on Residual-DCDM for
every instance, by 65.4--66.1\% on Darcy and 77.6--79.5\% on screened Poisson
(also in every screened stratum). Of the three residual-trained dense Darcy
seeds, one is indistinguishable from Residual-DCDM and the other two lower its
field error by 36.5\% and 9.1\%. In the tested architectures, dense
coefficient-adaptive directions beat hard-coded spectral ones, and the
energy-trained dense model is both better and more consistent across seeds.

\paragraph{Arithmetic cost of a network call.}
Table~\ref{tab:flops} compares one direction-network call with one
variable-coefficient stencil product. Network floating-point operations are
counted with PyTorch's FLOP counter (two per multiply-add); stencil counts are
analytic (9 per unknown for the 5-point and 13 for the 7-point operator). In
arithmetic, one call equals about $1.5\times10^4$ operator products in 2D and
$5.3\times10^3$ in 3D, so a six-call learned solve to $10^{-3}$ costs roughly
$9\times10^4$ operator products of arithmetic, against a few hundred
matvec-equivalents for CG (180 products plus vector updates). Measured GPU
times are closer because small stencil products are dominated by launch
overhead.

\begin{table}[h]
\centering
\caption{One network call is far more arithmetic than one operator product.
Times are medians of 200 synchronized float32 calls on one RTX~8000.}
\label{tab:flops}
\small
\begin{tabular}{lrrrr}
\toprule
Grid & Network GFLOP & Ratio to $Av$ & Network ms (batch 1 / 32) & $Av$ ms (batch 1 / 32) \\
\midrule
$62^2$ ($64^2$ grid) & $0.52$ & $1.5\times10^4$ & $1.34$ / $3.37$ & $0.15$ / $0.15$ \\
$126^2$ ($128^2$ grid) & $2.15$ & $1.5\times10^4$ & $1.34$ / $14.4$ & $0.15$ / $0.16$ \\
$32^3$ & $2.27$ & $5.3\times10^3$ & $1.52$ / $28.8$ & $0.22$ / $0.38$ \\
$64^3$ & $18.2$ & $5.3\times10^3$ & $7.57$ / $242$ & $0.22$ / $3.12$ \\
\bottomrule
\end{tabular}
\end{table}

\paragraph{Full-population work to accuracy.}\label{app:work_accuracy}
After fixing the analysis and promotion rule, we extended all paired
matched-state checkpoints from eight to 32 total operator products on the
complete 2D evaluation populations. Products 9--32 extrapolate beyond the
training depths. All cases reach every prespecified field- and energy-error
tolerance by product 32 for both learned objectives. Table~\ref{tab:work_accuracy}
reports the paired difference in mean censored hitting time; negative values
favor \method{}. Darcy passes its problem-level rule: every threshold favors
\method{}, and the required gain of at least one product for every seed occurs
at $10^{-5}$ and $10^{-6}$ for both metrics. Screened Poisson also favors
\method{} at every threshold, with identity-bootstrap intervals excluding zero,
but its gains are only $0.02$--$0.57$ products, so no threshold reaches the
predeclared one-product-per-seed relevance requirement.

The cross-problem rule therefore fails. Its exact no-late-reversal clause also
fails for screened seed 821 at product 32: \method{} is higher by
$1.35\times10^{-16}$ in field error and $6.88\times10^{-18}$ in energy error,
when both methods are already at approximately $10^{-12}$ error. We retain the
failure rather than waive it as numerical tolerance. We consequently treat
this as mixed post hoc evidence, not confirmation of a cross-problem work
advantage. The intervals resample shared identities and condition on the six
trained checkpoint pairs. The saved study receipt additionally records reached
fractions, censored means and quantiles, endpoints, residual-stopping field
errors, and the CG and Jacobi-PCG references.

\begin{table}[h]
\centering
\caption{The 32-product audit passes its Darcy rule but not its cross-problem
promotion rule. Entries are \method{} minus Residual-DCDM mean total products
to tolerance for each paired seed; negative values favor \method{}. The last
column is the 95\% shared-identity bootstrap interval for the seed-averaged
difference. All cases reach every listed tolerance by product 32.}
\label{tab:work_accuracy}
\scriptsize
\begin{tabular}{llrrrr}
\toprule
Metric & Tolerance & Seed 1 & Seed 2 & Seed 3 & 95\% interval \\
\midrule
\multicolumn{6}{l}{\textit{Darcy} (seeds 811--813)} \\
Field & $10^{-2}$ & $-0.53$ & $-0.55$ & $-0.37$ & $[-0.50,-0.46]$ \\
Field & $10^{-3}$ & $-0.59$ & $-0.63$ & $-0.59$ & $[-0.62,-0.59]$ \\
Field & $10^{-4}$ & $-0.89$ & $-0.90$ & $-0.91$ & $[-0.91,-0.89]$ \\
Field & $10^{-5}$ & $-1.08$ & $-1.11$ & $-1.10$ & $[-1.11,-1.09]$ \\
Field & $10^{-6}$ & $-1.26$ & $-1.37$ & $-1.38$ & $[-1.35,-1.32]$ \\
Energy & $10^{-2}$ & $-0.64$ & $-0.69$ & $-0.51$ & $[-0.63,-0.60]$ \\
Energy & $10^{-3}$ & $-0.83$ & $-0.85$ & $-0.74$ & $[-0.82,-0.79]$ \\
Energy & $10^{-4}$ & $-0.85$ & $-0.94$ & $-0.91$ & $[-0.92,-0.89]$ \\
Energy & $10^{-5}$ & $-1.02$ & $-1.09$ & $-1.11$ & $[-1.09,-1.06]$ \\
Energy & $10^{-6}$ & $-1.12$ & $-1.16$ & $-1.23$ & $[-1.18,-1.15]$ \\
\midrule
\multicolumn{6}{l}{\textit{Screened Poisson} (seeds 821--823)} \\
Field & $10^{-2}$ & $-0.28$ & $-0.27$ & $-0.25$ & $[-0.31,-0.22]$ \\
Field & $10^{-3}$ & $-0.23$ & $-0.29$ & $-0.29$ & $[-0.31,-0.23]$ \\
Field & $10^{-4}$ & $-0.21$ & $-0.27$ & $-0.26$ & $[-0.28,-0.21]$ \\
Field & $10^{-5}$ & $-0.26$ & $-0.24$ & $-0.22$ & $[-0.28,-0.20]$ \\
Field & $10^{-6}$ & $-0.38$ & $-0.36$ & $-0.40$ & $[-0.43,-0.33]$ \\
Energy & $10^{-2}$ & $-0.02$ & $-0.15$ & $-0.04$ & $[-0.08,-0.05]$ \\
Energy & $10^{-3}$ & $-0.03$ & $-0.08$ & $-0.03$ & $[-0.06,-0.03]$ \\
Energy & $10^{-4}$ & $-0.12$ & $-0.11$ & $-0.11$ & $[-0.14,-0.09]$ \\
Energy & $10^{-5}$ & $-0.30$ & $-0.29$ & $-0.33$ & $[-0.37,-0.25]$ \\
Energy & $10^{-6}$ & $-0.52$ & $-0.48$ & $-0.57$ & $[-0.57,-0.47]$ \\
\bottomrule
\end{tabular}
\end{table}

\paragraph{Classical baselines and time to tolerance.}
Table~\ref{tab:tolerance} compares operator products and measured time to
residual tolerance on one fixed 32-case Darcy batch with the
validation-selected matched recurrent-state checkpoints. Each time is the
median of 600 repeats; each repeat times all methods once in random order,
synchronizing the device before each call; the block medians were saved. An
earlier run that timed each method in one contiguous block gave 1.18 versus
0.73~ms per case (\method{} versus Residual-DCDM) at $10^{-3}$ and 0.48 versus
0.71 at $10^{-2}$, and its CG, Jacobi-PCG, and single-operator-product times
were 1.7--2.1 times the interleaved values; its $10^{-3}$ gap does not
reproduce, so all entries come from the interleaved run. These single-GPU measurements are not cross-platform claims and cover one batch and residual
tolerances only; a multi-batch error-versus-time study is future work.

\begin{table}[h]
\centering
\caption{The learned solvers need far fewer operator products than CG and
Jacobi-PCG to reach residual tolerance. Products exclude the common product
that forms the initial residual; each count is the smallest number at which
at least 16 of the 32 Darcy cases reach the tolerance. Times are median
milliseconds per case over 600 randomly interleaved repeats on one RTX~8000;
they include per-step network inference, vector work,
and Jacobi diagonal construction, and exclude checkpoint loading and the common
warm-start inference. All 32 cases reach each tolerance for every method; the
learned solvers need 3--7 products per case. Paired bootstrap 95\%
intervals for the \method{}/Residual-DCDM time ratio are $[0.992,1.002]$ at
$10^{-3}$ and $[0.793,0.801]$ at $10^{-2}$. AMG-PCG results follow the table.}
\label{tab:tolerance}
\small
\begin{tabular}{lrrrr}
\toprule
& \multicolumn{2}{c}{$10^{-2}$} & \multicolumn{2}{c}{$10^{-3}$} \\
Method & Products & ms/case & Products & ms/case \\
\midrule
\method{} & \textbf{4} & \textbf{0.486} & \textbf{6} & \textbf{0.735} \\
Residual-DCDM & 5 & 0.610 & \textbf{6} & \textbf{0.737} \\
Jacobi-PCG & 94 & 0.993 & 125 & 1.319 \\
CG & 140 & 1.442 & 180 & 1.850 \\
\bottomrule
\end{tabular}
\end{table}

At the same eight-product count, seven-step vanilla CG and Jacobi-PCG give respectively
$7.982\times10^{-2}$ and $7.543\times10^{-2}$ on Darcy, and both give
$2.968\times10^{-1}$ on screened Poisson. Starting instead after six
Residual-DCDM corrections, raw
residual, projected residual, raw Jacobi, and projected Jacobi tails reach
$(2.397,2.306,2.386,2.276)\times10^{-4}$ on Darcy and
$(5.133,4.943,5.133,4.943)\times10^{-5}$ on screened Poisson. These controls
use exact line steps and the identical warm starts, prefixes, and operator-product count.

Known-stencil exact correction in the first 32 sine modes reaches
$4.630\times10^{-5}$ on Darcy, between spectral and dense energy tails. AMG-PCG
reaches $5.313\times10^{-5}$ after three V-cycles and
$9.157\times10^{-10}$ after seven, with hierarchy setup charged separately.
For the coefficient-specific timing study, assembly and hierarchy setup take
median 1.30 and 22.51 ms, and 16 one-cycle solves together take 23.58 ms on one
CPU thread.
These controls delimit the learned-direction results under a product-limited
matrix-free interface; a reusable hierarchy or unrestricted iteration should
be preferred when available.

\FloatBarrier
\subsection{Fresh-data confirmation and additional experiments}\label{app:rebuttal}
This appendix collects the discussion-period experiments. For the fresh-data
confirmations, checkpoints and analysis were fixed before model scoring (for
Darcy, before generating the masks). Hashed manifests and protocols record that
chronology. Later sweeps, diagnostics, and stress tests are identified below as
post hoc; their presence in the archive does not make their analysis
prespecified. The supplementary README maps results to manifests, per-case
outputs, scripts, and known packaging omissions.

\paragraph{Fresh Darcy test.}
We fixed the original E-DCDM (sine-32, raw) and Residual-DCDM checkpoints
(three paired seeds), the solver, the metrics and the analysis, saved the hashed
manifest, and only then generated 256 new Darcy masks with a Python
reimplementation of the public Gaussian-field recipe. It matches the public data
on descriptive checks but is not byte-identical to the original generator. All
256 masks are unique, and none exactly matches a mask in the public training set
(5,000), the public resolution-test set (1,000) or our original evaluation set
(1,000). One record-keeping step failed for one warm-start network after its
metrics were computed; we fixed only that step, discarded the partial output
unread, and rescored. Masks, checkpoints, solver, metrics and analysis did not change.
Table~\ref{tab:rb_fresh} gives per-seed results after eight operator products
(geometric mean over 16 warm-start networks). The interval resamples masks with
checkpoints fixed and does not include training-seed variation, which the three
seeds show directly. \method{}'s energy-norm error is 0.14 to 0.17 times
Residual-DCDM's.

\paragraph{Fresh screened-Poisson test.}
Before scoring any model, we fixed the validation-selected checkpoints of both
objectives and the analysis, then generated new forcings from the training
distribution for 128 public masks not used in any earlier screened-Poisson
follow-up. All four warm-start groups (FNO or U-Net crossed with in- or
out-of-distribution forcing), all 512 paired inputs and all three same-seed
comparisons favor \method{}. Absolute \method{} field errors are
$1.6\times10^{-10}$ to $2.4\times10^{-9}$ (group means), so this is a ranking check
rather than a practical accuracy claim.

\paragraph{Resolution (secondary).}
Specified after the fresh $64^2$ result: on 128 new $128^2$ masks, the sine-32
checkpoints trained at $64^2$ and applied without retraining give field-error
ratio $0.390$ $[0.369,0.412]$ (one seed pair; 16/16 warm-start networks favor
\method{}; energy $0.437$; true residual $1.15$, favoring Residual-DCDM).

\begin{table}[h]
\centering
\caption{Fresh 2D tests: field error of \method{} divided by Residual-DCDM's after
eight operator products (geometric mean over warm-start networks).}
\label{tab:rb_fresh}
\small
\setlength{\tabcolsep}{5pt}
\begin{tabular}{lllr}
\toprule
Test & Pair & Residual-DCDM field error & Ratio \\
\midrule
Darcy, 256 new masks & seed 1 & $6.02\times10^{-6}$ & 0.120 \\
 & seed 2 (selected) & $6.31\times10^{-6}$ & 0.098 $[0.093,0.104]$ \\
 & seed 3 & $6.34\times10^{-6}$ & 0.098 \\
\midrule
Screened, 128 new masks & same-seed 1 & -- & 0.139 \\
 & same-seed 2 & -- & 0.144 \\
 & same-seed 3 & -- & 0.109 \\
 & validation-selected pair & -- & 0.096 $[0.092,0.101]$ \\
\bottomrule
\end{tabular}
\end{table}

\subsubsection{Coarse-space selection and state weighting}\label{app:normalizer_selection}
\paragraph{Coarse-space size and group reweighting.}
On a separate 256-mask fresh Darcy sweep set, all seven coarse-space candidates we trained (sine
8/32/64 or 32 local hats, raw or mean-matched; sine-32 raw only) have field error
between $5.1\times10^{-7}$ and $7.7\times10^{-7}$ after eight products, versus about
$6.3\times10^{-6}$ for Residual-DCDM and $1.1$ to $1.2\times10^{-5}$ for the
coarse-free normalizer. A post hoc sweep (three seeds per PDE, same fresh tests)
added 1 and 4 sine modes (Table~\ref{tab:rb_modes}). A second control trained the
energy loss with the coarse-free weight times one constant per (correction step,
starting-guess source) group, matching the group medians of the coarse $Z$ on
training states (Darcy factors 0.41 to 51.7). Group reweighting recovers about
two thirds of the log gap between coarse-free and sine-32, but per-state coarse
weighting is still better and wins 93\% (Darcy) and 86\% (screened) of paired
seed-cases. On the training states the coarse denominator's group medians span
$275\times$ (Darcy) and $112\times$ (screened), versus $2.3\times$ and $2.1\times$
for the coarse-free one. In 3D the 64-hat denominator spans only $5.6\times$
(coarse-free $5.5\times$), consistent with its small effect there, but on
elasticity the polynomial denominator spans $4{,}780\times$ while coarse weighting
helps only 4\% on the original loads ($0.956$ $[0.947,0.965]$; 1 to 9\% by seed)
and not at all on new loads ($1.005$ $[0.997,1.013]$). Weight spread is therefore
not a rule for when coarse weighting is needed.

\begin{table}[h]
\centering
\caption{Small coarse spaces and group reweighting (energy loss, raw scale, three
seeds; median field error after eight products on the fresh test sets; screened
uses the 128 new masks with reused forcings). Ratios are to sine-32.}
\label{tab:rb_modes}
\small
\begin{tabular}{lrrrr}
\toprule
& \multicolumn{2}{c}{Darcy (256 fresh masks)} & \multicolumn{2}{c}{Screened (128 new masks)} \\
Normalizer & field error & ratio & field error & ratio \\
\midrule
Sine-32 (default) & $6.20\times10^{-7}$ & 1.00 & $8.93\times10^{-10}$ & 1.00 \\
Sine-4 & $5.91\times10^{-7}$ & 0.95 & $5.98\times10^{-10}$ & 0.67 \\
Sine-1 & $1.42\times10^{-6}$ & 2.28 & $3.71\times10^{-9}$ & 4.16 \\
Group-reweighted coarse-free & $1.60\times10^{-6}$ & 2.58 & $1.60\times10^{-9}$ & 1.79 \\
Coarse-free & $1.12\times10^{-5}$ & 18.1 & $5.92\times10^{-9}$ & 6.63 \\
\midrule
Residual-DCDM & $6.3\times10^{-6}$ & 10.2 & -- & -- \\
\bottomrule
\end{tabular}
\end{table}
Per seed, sine-4 beats sine-32 on 61--70\% (Darcy) and 66--87\% (screened) of
paired cases; with one mode, one screened seed trails coarse-free. Group-reweighted
per-seed medians are $1.69/0.99/1.60\times10^{-6}$ (Darcy) and
$1.60/2.70/0.97\times10^{-9}$ (screened). A cluster retrain of sine-32 moved its
screened median $1.33\times$, so smaller gaps should not be treated as robust
improvements on the basis of this study alone.

\paragraph{Development-data selection procedure.}
With solved development cases at the target grid: train nine candidates (seven
coarse-normalizer configurations and two coarse-free scalings) with three seeds each; score
$\|e_7\|_2/\|e_0\|_2$ on development operators, averaged within and then across
warm-start architectures; take the median over seeds; pick the lowest (ties
within 1\%). The rule was written after the candidates were trained but before any of its
development scores existed; no tie occurred. It chose
sine-8 (mean-matched) for Darcy $64^2$ and 32 local hats (mean-matched) for
screened Poisson; on new masks, checked after the choice, these reached 0.830 and
0.682 of sine-32's field error. Resampling half of the development operators
reproduced the selections in 773/1,000 Darcy and 804/1,000 screened-Poisson
subsets. Those subsets reuse development data and are not independent
validation. A label-free selection score based on seven-step energy decrease
did not distinguish the candidates. The $64^2$ choice did not transfer to $128^2$
(0.793 at $64^2$, 1.021 at $128^2$ on the same 128 masks). Rescoring the same $64^2$-trained candidates on solved $128^2$ development
operators, without retraining, and fixing the choice before 256 new masks were
prepared selected sine-64 (raw), at
$0.918$ $[0.899,0.937]$ of sine-32, ranked first of nine. The target-grid test was specified before
its new masks existed, but its development data came from the earlier failed
transfer, so it is secondary evidence. The $64^2$ follow-up checks were specified
after candidate selection. Without solved cases, sine-32 is a tested default
for these two 2D families only; neither this procedure nor the small-mode sweep
establishes a general rule for other operators.

\subsubsection{Static linear elasticity}\label{app:elasticity}
Static SPD linear elasticity on meshes from the public SEAT2D-GNN dataset~\citep{Matray2025SEAT}, with a
graph network and a 12-function polynomial coarse normalizer; 174 held-out cases
in 29 geometry groups; intervals resample groups with checkpoints fixed
(Table~\ref{tab:rb_seat}). Both Residual-DCDM models (original and a learning-rate
and clipping sweep selected on development data) lower the true residual (0.373
and 0.405 of start) but not the field error; \method{} does the opposite (true
residual 1.13 of start). Training both objectives five times longer gives ratio
$0.043$ $[0.040,0.045]$ ($0.048$ with both at learning rate $10^{-3}$).
On new 45-degree loads for the same cases, \method{}'s field error after seven
corrections is 0.58 (Residual-DCDM 0.99; ratio $0.58$ $[0.53,0.65]$), but its true
residual rises to 2.6 times its start (Residual-DCDM 1.37).
Because a residual tolerance cannot stop \method{} here, we tested a label-free
rule: the exact energy decrease $d_j=(p_j^\top r)^2/(p_j^\top Ap_j)$ of each step
gives a delayed lower bound on relative energy error,
$\hat\epsilon_k^2=\sum_{k<j\le k+4}d_j/\sum_{j\le k+4}d_j$ (it held in all runs).
Stopping when $\hat\epsilon_k\le0.1$ (picked post hoc from 0.3/0.2/0.1, delay from
2/4) took a median of 14 products (90th percentile 24) and left field error at most
0.171 in 97\% of 522 case-seed runs (median 0.068). These are post hoc tests on
one family.

\begin{table}[h]
\centering
\caption{Linear elasticity (SEAT2D-GNN meshes, 174 held-out cases): relative field
error, geometric mean over cases and three seeds.}
\label{tab:rb_seat}
\small
\begin{tabular}{llr}
\toprule
Method & Work & Field error \\
\midrule
\method{} & 7 corrections & 0.0855 \\
Residual-DCDM & 7 corrections & 1.010 \\
CG / Jacobi-PCG & 7 products & 0.997 / 0.997 \\
CG / Jacobi-PCG & products to reach 0.0855 & 363 / 331 \\
AMG, rigid-body modes (CPU) & 7 V-cycles & 0.103 \\
AMG, rigid-body modes (CPU) & V-cycles to reach 0.0855 & 8 \\
\bottomrule
\end{tabular}
\end{table}

\paragraph{Deployment cost.}
Tables~\ref{tab:rb_batch32}--\ref{tab:rb_field_targets} give all six GPU methods
on the same 32 cases per setting. Darcy $128^2$ uses \method{} and Residual-DCDM
checkpoints trained on $128^2$ recurrent states. ``Fastest classical'' in the main
text is chosen after measurement. Batch-32 times use the first fixed budget at
which 16 of 32 cases reach the target; batch-1 times stop each case individually
with a check after every product. Data upload, checkpoint loading and screened
input normalization are not timed. Field targets were not timed directly;
extrapolating the fastest classical method's measured times linearly from its two
nearest budgets gives about 1.7, 5.6 and 0.9~ms per case to field error $10^{-3}$
at batch 32, versus 1.00, 4.10 and 0.49~ms for \method{} at its budget. After eight
products, mean field error and batch-32 time are $6.67\times10^{-7}$/1.41~ms
(\method{}), $7.35\times10^{-6}$/1.39~ms (Residual-DCDM) and $0.096$/0.66~ms
(warm-start Jacobi-PCG) on Darcy $64^2$; $1.40\times10^{-3}$/4.10, $2.92\times10^{-2}$/4.10
and $0.123$/0.78 on Darcy $128^2$; $1.38\times10^{-10}$/1.14, $1.43\times10^{-9}$/1.16
and $0.093$/0.33 on screened Poisson. CPU AMG with the assembled matrix brings all
32 Darcy $128^2$ cases to field error $10^{-3}$ within six V-cycles and 27 to residual
$10^{-3}$ within seven; screened Poisson reaches residual $10^{-3}$ in four. We do
not rank CPU V-cycles against GPU products by time, and claim no advantage over
matrix-aware solvers.

The Darcy $64^2$ AMG entry in Table~\ref{tab:cost_main} uses the same first
32 deployment cases and the Darcy $128^2$ AMG settings: zero start,
PyAMG 5.3.0 symmetric smoothed aggregation with
\texttt{max\_coarse=10}, and NumPy seed $20261110+i$ for case $i=0,\ldots,31$.
Of 32 cases, 6 reach field error $10^{-3}$ after four V-cycles, 31 after five,
and all 32 after six; hence the table's half-population budget is five.
All cases reach residual $10^{-3}$ within seven V-cycles. All 20-cycle field,
energy and true-residual trajectories, the protocol, input hashes and replay
scripts are supplied under \texttt{darcy64\_amg/} in the supplement. The inputs
are the pinned primary-release Darcy test archive; CPU timings from this
control are not used in the GPU runtime comparison.

\begin{table}[htbp]
\centering
\caption{Deployment timing at batch 32 (median ms per case, 32 cases per setting, randomly interleaved repeats on one GPU; neural warm-start inference and the initial product are timed). Products are the first fixed budget at which 16 of 32 cases reach the relative-residual target; ``8 products'' is the equal-budget point.}
\label{tab:rb_batch32}
\scriptsize
\begin{tabular}{llrrrrr}
\toprule
& & \multicolumn{2}{c}{residual $10^{-2}$} & \multicolumn{2}{c}{residual $10^{-3}$} & 8 products \\
Setting & Method & products & ms & products & ms & ms \\
\midrule
Darcy $64^2$ & \method{} & 5 & 1.004 & 7 & 1.272 & 1.412 \\
 & Residual-DCDM & 6 & 1.138 & 7 & 1.262 & 1.393 \\
 & CG (zero) & 138 & 2.638 & 178 & 3.406 & 0.155 \\
 & CG (warm) & 141 & 3.179 & 181 & 4.015 & 0.648 \\
 & Jacobi-PCG (zero) & 96 & 1.829 & 124 & 2.372 & 0.164 \\
 & Jacobi-PCG (warm) & 95 & 2.295 & 126 & 3.000 & 0.655 \\
\midrule
Darcy $128^2$ & \method{} & 11 & 5.685 & 15 & 7.788 & 4.098 \\
 & Residual-DCDM & 13 & 6.705 & 16 & 8.287 & 4.097 \\
 & CG (zero) & 289 & 8.420 & 375 & 10.941 & 0.240 \\
 & CG (warm) & 300 & 9.328 & 385 & 11.805 & 0.754 \\
 & Jacobi-PCG (zero) & 205 & 6.229 & 268 & 8.143 & 0.263 \\
 & Jacobi-PCG (warm) & 220 & 7.229 & 273 & 8.844 & 0.775 \\
\midrule
Screened $64^2$ & \method{} & 2 & 0.367 & 3 & 0.492 & 1.142 \\
 & Residual-DCDM & 2 & 0.363 & 3 & 0.485 & 1.158 \\
 & CG (zero) & 33 & 0.454 & 57 & 0.776 & 0.114 \\
 & CG (warm) & 16 & 0.442 & 42 & 0.787 & 0.340 \\
 & Jacobi-PCG (zero) & 32 & 0.455 & 56 & 0.772 & 0.115 \\
 & Jacobi-PCG (warm) & 16 & 0.447 & 42 & 0.805 & 0.334 \\
\bottomrule
\end{tabular}
\end{table}
\begin{table}[htbp]
\centering
\caption{Single-case latency (batch 1) with per-case stopping: median over the 32 cases of each case's median latency (ms) and median products to the relative-residual target. Every method reached both targets on all 32 cases.}
\label{tab:rb_batch1}
\scriptsize
\begin{tabular}{llrrrr}
\toprule
& & \multicolumn{2}{c}{residual $10^{-2}$} & \multicolumn{2}{c}{residual $10^{-3}$} \\
Setting & Method & products & ms & products & ms \\
\midrule
Darcy $64^2$ & \method{} & 5 & 9.291 & 7 & 12.358 \\
 & Residual-DCDM & 6 & 10.788 & 7 & 12.433 \\
 & CG (zero) & 138.5 & 83.888 & 179.5 & 108.606 \\
 & CG (warm) & 141.5 & 88.951 & 181 & 113.115 \\
 & Jacobi-PCG (zero) & 96 & 59.020 & 124.5 & 76.570 \\
 & Jacobi-PCG (warm) & 95.5 & 62.134 & 127 & 81.389 \\
\midrule
Darcy $128^2$ & \method{} & 11 & 20.265 & 15 & 27.617 \\
 & Residual-DCDM & 13 & 23.901 & 16 & 29.650 \\
 & CG (zero) & 289 & 178.467 & 375 & 230.731 \\
 & CG (warm) & 300 & 187.982 & 387 & 241.992 \\
 & Jacobi-PCG (zero) & 206 & 127.812 & 268.5 & 165.723 \\
 & Jacobi-PCG (warm) & 220 & 140.396 & 275 & 174.483 \\
\midrule
Screened $64^2$ & \method{} & 2 & 4.797 & 3 & 6.348 \\
 & Residual-DCDM & 2 & 4.783 & 3 & 6.327 \\
 & CG (zero) & 33 & 14.852 & 57 & 25.653 \\
 & CG (warm) & 16 & 10.132 & 42.5 & 22.027 \\
 & Jacobi-PCG (zero) & 32 & 14.709 & 56.5 & 25.804 \\
 & Jacobi-PCG (warm) & 16 & 10.230 & 42.5 & 22.277 \\
\bottomrule
\end{tabular}
\end{table}
\begin{table}[htbp]
\centering
\caption{Operator products until 16 of 32 cases reach relative field error $10^{-2}$ / $10^{-3}$ / $10^{-4}$ (same cases and checkpoints as the timing study; every method reaches every listed target on all 32 cases).}
\label{tab:rb_field_targets}
\scriptsize
\begin{tabular}{lrrrrrr}
\toprule
Setting & \method{} & Residual-DCDM & CG (zero) & CG (warm) & Jacobi-PCG (zero) & Jacobi-PCG (warm) \\
\midrule
Darcy $64^2$ & 3/5/6 & 4/6/7 & 92/132/171 & 87/135/173 & 61/90/118 & 59/91/123 \\
Darcy $128^2$ & 6/8/11 & 10/13/16 & 174/255/343 & 178/271/356 & 128/183/244 & 127/199/253 \\
Screened $64^2$ & 2/3/4 & 3/3/4 & 45/67/88 & 30/50/70 & 44/67/87 & 30/50/70 \\
\bottomrule
\end{tabular}
\end{table}

\subsubsection{Training cost}\label{app:training_cost}
The original training timers start after the shared training states are loaded
and include correction training, validation and checkpoint saving. We re-ran the
paired pipeline on one GPU: one shared build (recurrent states, coarse basis,
normalizer $Z$) and three trainings per objective per PDE
(Table~\ref{tab:rb_train}). Only the energy loss reads $Z$, the coarse basis or the
Gram matrices $V^\top AV$. Re-timing the Darcy Gram construction from scratch took
21.7~s on one CPU thread for all 1,600 training and validation rows (matching the
stored matrices to $5\times10^{-15}$). Charging the whole shared build plus Gram
construction to \method{} adds 2.1\% (Darcy) and 1.5\% (screened) to one training,
so one \method{} model costs 1.01 and 1.02 times Residual-DCDM; differences of
about 1\% are within timing noise on the shared host. The selection procedure
above multiplies training by the number of candidates (27 trainings instead of
three); the default needs no search. Recalibration at a new grid reuses the
trained candidates but requires solved development cases, whose solve cost was
not timed. Upstream warm-start training, initial warm-start predictions, data
download, and environment setup are identical between the paired objectives
and are not included in these correction-pipeline timings.

\begin{table}[h]
\centering
\caption{Correction-training replay (wall-clock seconds, one Quadro RTX 8000).
The build generates shared states, basis and normalizers; Darcy Gram construction
from scratch takes a further 21.7 CPU seconds. The last column divides training
time only and excludes the build; the conservative all-normalizer-work ratios in
the text are 1.01 and 1.02. Upstream warm-start training and setup are excluded.}
\label{tab:rb_train}
\small
\begin{tabular}{lrrrr}
\toprule
PDE & Shared build & 3 \method{} & 3 Residual-DCDM & Ratio \\
\midrule
Darcy & 18.9 & 5902.2 & 5966.7 & 0.989 \\
Screened Poisson & 6.8 & 1403.1 & 1400.3 & 1.002 \\
\bottomrule
\end{tabular}
\end{table}

\end{document}